\documentclass{iopjournal}
\usepackage{graphicx}
\usepackage{subcaption}
\usepackage{float}
\usepackage{caption}
\usepackage{ragged2e}
\usepackage{blindtext}
\usepackage{booktabs}
\usepackage{amsmath}
\usepackage{amssymb}
\usepackage{soul}
\usepackage[dvipsnames]{xcolor}
\usepackage{multicol}
\usepackage[final]{microtype}
\begin{document}
\justifying

\articletype{Paper} 

\title{Axisymmetric Study of Runaway Beam Termination of Vertically Displaced Mitigated ITER Major Disruption using JOREK}

\author{Trivesh Kant$^{1,2,*}$\orcid{0009-0000-2344-8156}, F J Artola$^{3}$\orcid{0000-0001-7962-1093}, Amit K. Singh$^{1,2,4}$\orcid{0000-0001-8350-9459}, Indranil Bandyopadhyay$^{1,2,4}$\orcid{0000-0001-7334-2683} and JOREK team$^{@}$}

\affil{$^1$Institute for Plasma Research, Bhat, Gandhinagar 382428, Gujarat, India}\\
\affil{$^2$Homi Bhabha National Institute (HBNI), Anushaktinagar, Mumbai 400094,
Maharashtra, India}\\
\affil{$^3$ITER Organization, Route de Vinon sur Verdon, 13067 St Paul Lez Durance Cedex, France}\\
\affil{$^4$ITER-India, Institute for Plasma Research, Bhat, Gandhinagar 382428,
Gujarat, India}\\
\vspace{1em}

\affil{$^@$ See the author list of M. Hoelzl et al 2026 Nucl. Fusion 66 116006}\\

\vspace{1em}
\affil{$^*$Author to whom any correspondence should be addressed.}

\email{trivesh16kant@gmail.com}


\begin{abstract}
\justifying
In this paper, we investigate the impact of neon (Ne) injection on runaway electrons (REs) during the mitigation of an ITER 15 MA plasma using axisymmetric coupled MHD–RE fluid simulations with the JOREK code without simulating 3D instability, magnetic stochasticity, recovery of magnetic surfaces, or spatially resolved runaway impact damage. Rather simulations are performed specifically for RE avalanche generation and termination of so formed RE beam during Vertical Displacement Events (VDEs), taking into account scrape-off of the plasma column. First, we investigate the impact of hydrogen (H) and Ne injections on the maximum avalanche multiplication. We identify the optimal assimilated quantities within the capabilities of the ITER Disruption Mitigation System (DMS) that reduce the avalanche multiplication while ensuring adequate mitigation of electromagnetic (EM) and thermal loads on the current quench (CQ) phase. Second, we quantify the impact of the assimilated Ne quantity on the total magnetic energy channeled to REs. For this study, we artificially trigger an MHD-induced RE termination whenever $q_{95}$ drops below a prescribed threshold by increasing the perpendicular RE transport coefficient ($D_{RE}^{\perp}$) for $\sim$ 0.54 ms, after which its initial lower value is restored, mimicking the reformation of magnetic surfaces and the subsequent re-avalanche of RE beam. Multiple termination–reformation cycles are observed within a single disruptive event (up to eight for high Ne injection) due to the large RE avalanche for ITER, unless each termination efficiently reduces the runaway current below 0.01\% of its pre-termination value. Third, we also quantify enhanced impact of a slow long termination of RE beam on total magnetic energy channeled when compared to fast short RE terminations.

\end{abstract}

\newpage
\begin{multicols}{2}
\section{INTRODUCTION}
\justifying

Disruption is an undesired off-normal event arising from various large scale MHD instabilities \cite{Wesson1989, Huysmans1999}, which lead to the formation of stochastic magnetic field that can abruptly terminate the plasma discharge in tokamaks \cite{Gorbunov1964, Waddell1979}, resulting in substantial electromagnetic (EM) and thermal loads on the plasma-facing components (PFCs). It primarily occurs in two phases, beginning with a sudden loss of pre-disruption plasma thermal energy via conduction, convection, and radiation known as thermal quench (TQ) \cite{IB2025}, followed by a decay of the plasma current ($I_p$) driven due to enhanced plasma resistivity ($\eta$) in a cold post-TQ plasma, referred to as current quench (CQ). During the TQ, a significant fraction of the plasma thermal energy is lost over a very short time interval, of the order of a millisecond (ms), leading to a rapid cooling of the plasma from temperatures of the order of kilo electron-Volt (keV) to a few eV \cite{Zohm}. Following this cooling, the post-TQ temperature in unmitigated disruptions, which is around a few eV, is determined by the balance between Ohmic heating and the energy losses, which are dominated by impurity radiation. The strong dependence of plasma $\eta$ on temperature results in an increase by several orders of magnitude during the CQ phase, which in turn drives the decay of plasma current on the resistive diffusion time scale \cite{Hender}.\\
\vspace{1em} 
Due to the high plasma inductance, a strong toroidal electric field is induced during the CQ phase. When this field exceeds the minimum value known as the critical electric field $E_c$, it accelerates electrons to relativistic energies, thus forming REs. For a sufficiently large $E_{||}/E_c$ ratio, an exponentially amplified RE avalanche begins from an initial population of seed electrons, which represents a small fraction of the bulk plasma density and is generated through various primary mechanisms during a disruption, eventually forming a several-MA RE beam \cite{Boozer2015, Datta}. In JET, RE energies of up to $\sim 20$ MeV have been reported \cite{creux2015}. In larger tokamaks such as ITER, the energy gain from the electric field is limited by synchrotron radiation losses, which increase with electron energy in the curved magnetic geometry \cite{Martin1998, MartinPRL2010}. Nevertheless, the resulting RE energies are still sufficient to cause significant damage in ITER.

\vspace{0.5em} 
Primary mechanisms include Dreicer mechanism, in which small-angle Coulomb collisions continuously diffuse thermal electrons into the runaway region of momentum space \cite{Dreicer}, Compton scattering that involves the interaction of $\sim$MeV photons with bulk plasma electrons, Tritium $\beta$-decay in a D$-$T fusion produces energetic electrons \cite{Bre2019, Ekmark204, Martin2017} and hot-tail mechanism, which is significant when a rapidly cooling plasma contains coexisting hot and cold electron populations \cite{Smith}, all contribute to the runaway source. The avalanche process occurs through large-angle (knock-on) collisions between runaway seed electrons and bulk plasma electrons \cite{Bre2019, Martin2015, Rosenbluth1997}, while bound electrons from partially ionized atoms can also act as target species for avalanche multiplication \cite{Hesslow2019}. The strength of avalanche multiplication is quantified by the local RE avalanche gain factor \cite{Wang2025},
\begin{equation}
g_{\mathrm{RE}}=\frac{n_{\mathrm{RE}}}{n_{\mathrm{seed}}}
=\frac{j_{\mathrm{RE}}}{j_{\mathrm{seed}}}
\propto \exp(\Delta\psi)
\label{eq:gain_expression}
\end{equation}
where $n_{\mathrm{RE}}$ and $j_{\mathrm{RE}}$ denote the RE number density and current density, respectively, $n_{\mathrm{seed}}$ and $j_{\mathrm{seed}}$ are the initial seed electron number density and current density, and $\Delta\psi$ is the change in poloidal magnetic flux.\\
\vspace{1em} 
Following the avalanche process, REs can carry a substantial fraction of the pre-disruption plasma current \cite{Bandaru2024, Martin2017, Vallhagen2020}. Any uncontrolled loss of RE beam can lead to severe localized energy deposition on PFCs, causing deep surface melting and potentially compromising their structural integrity \cite{Raty2026, Raty2026W, Matthews, Nygren, Reux} and these consequences are expected to be severe in large reactor devices such as ITER. In ITER, an unmitigated RE beam carrying currents of up to $\sim$10 MA can deposit its energy locally within a very short time, resulting in severe PFC damage, extended machine downtime, and, in the worst case, replacement of damaged components \cite{Raty2026W, Martin2017}. Therefore, it is crucial to assess the impact of disruptions and REs in ITER and to develop effective mitigation strategies capable of safely dissipating the RE beam energy \cite{Bandaru2024}.\\

\vspace{1em} 
A DMS is employed with the main purpose to mitigate the impact of disruptions, including intense thermal loads during TQ, electromagnetic loads during CQ, and the damage during RE de-confinement \cite{Eidietis}. Over the past decade, massive material injection has emerged as the most promising approach for RE mitigation that has been investigated, whereas mitigation by introducing passive coil has shown promising results in RE mitigation as well. The ITER DMS is currently based on the shattered pellet injections (SPI) of Ne and protium (H), either in a single stage or multiple stages \cite{Lehnen1}. Massive material injection enhances radiative cooling of the plasma, thereby reducing the thermal loads on plasma-facing components and shortening the CQ duration \cite{Trivesh2026}, which consequently helps reduce the magnitude of poloidal halo forces during the vertical motion of the plasma. In addition to minimizing heat and EM loads, high-Z impurity injection additionally contributes to enhancing avalanche multiplication to form more REs, due to reduction in $T_e$ by radiation and causing $E>E_c$ in the confined region with impurity providing a greater number of bound electrons as target species for knock-on collisions \cite{Hesslow2019}. 

\vspace{1em} 

Failure to avoid or effectively mitigate REs ultimately results in the deposition of their energy onto PFCs during the final loss, or termination phase. Determining the maximum tolerable RE current ($I_{RE}$) at beam termination remains an important scientific challenge for predicting the severity of wall loading and establishing the level of mitigation required to prevent unacceptable damage to the vessel components \cite{Paz2019}. Since the magnetic energy carried by REs scales with $I_{\mathrm{RE}}^{2}$, minimizing the probability of RE production is of key importance.

\vspace{1em} 
Recent axisymmetric JOREK studies have shown that the vertical motion of the plasma column has a crucial impact in RE generation in ITER. Wang \textit{et al.} \cite{Wang2025} showed that the vertical motion opens flux surfaces, on which REs are then lost to the wall, thereby reducing the maximum potential avalanche gain compared with the case without vertical motion. They studied the types of disruptions and the direction of the plasma’s vertical motion for Ne- and H-mitigated disruptions, focusing mainly on RE avoidance, while the termination and energy conversion of the RE beam were not studied. Also, Bandaru \textit{et al.} \cite{Bandaru2025} studied major disruptions (MD) with upward and downward VDEs, including first and second Ne injections and Ne flushout by deuterium (D). However, only two first-injection Ne quantities were compared in full, and the 2D beam termination ignored the MHD constraints on $q_{95}$. So, in the present work, these MHD constraints are included to assess impact on the energy conversion. In parallel, the 1D DREAM study by Votta \textit{et al.} \cite{Lorenzo2026} added reduced RE scrape-off, plasmoid-drift deposition, hyper-resistive transport and an updated Compton seed to assess RE generation in SPI-mitigated ITER disruptions. It found that avoiding a multi-megaampere (MA) beam requires a long pre-TQ phase, high D assimilation with limited Ne and a very small seed. None of these studies scanned the assimilated Ne and H quantities against the avalanche gain and the repeated termination-regeneration of RE beam within a single discharge. Both issues have been addressed in this paper, starting with the identification of Ne \& H mixtures for which the halo currents remain within the ITER EM load limits and the maximum avalanche gain is reduced by several orders of magnitude, while keeping the CQ time between 50 and 150~ms. For modeling the termination consistently with MHD stability limits, a short RE beam terminations are triggered whenever $q_{95}$ drops to 2 and prescribe the \textit{post-termination current} (PTC), i.e.\ the residual RE current left after each termination, which re-generates next RE beam. By choosing PTC, a constant (fixed at 350~kA), or more realistic fractions varying as 10\%, 1\%, 0.1\% and 0.01\% of the pre-termination peak $I_{RE}$ value) and the Ne quantity, we quantify the number of regeneration and terminations of RE beam and the total magnetic energy channeled to the REs along with deposited onto the PFCs during terminations and has been compared with long RE termination scenarios.

\vspace{1em} 
The remainder of this paper is organized as follows. Section 2 describes the numerical methodology, including the JOREK code, the ITER plasma scenario, and the simulation setup. Section 3 presents the simulation results on RE avalanche generation, beam termination, and the associated magnetic-to-kinetic energy deposition on PFCs. Finally, Section 4 summarizes the main findings and discusses possible directions for future work.

\section{Methodology}
\subsection{The JOREK code and Modeling assumptions}
\noindent The simulations presented in this work have been performed using the non-linear MHD code JOREK \cite{Hoelzl2021, Hoelzl2026}. The code includes reduced MHD, full MHD, and hybrid kinetic-fluid models; the present study employs the reduced MHD model with RE and impurity physics. In this model, the time evolution of the deuterium ion mass density and the total impurity mass density is solved without explicitly evolving the individual impurity charge-state densities. Although JOREK also includes more advanced impurity models \cite{Dhu2021PPCF}, we have adopted a simpler impurity treatment to explore a large number of simulations with simpler assumptions. This allows us to isolate and identify the underlying simpler physical dependencies more clearly.
 \\
\vspace{1em} 
In the present simulations, a single-temperature model is adopted for ions and electrons, while neutral atoms of the main plasma species are neglected. To avoid numerical difficulties associated with density divergence and to reduce the computational cost, the parallel plasma velocity, $v_{||}$, is set to zero whereas losses in the halo are given by parallel conduction and Dirichlet boundary conditions for the temperature. REs are treated as a separate fluid species, distinct from the background plasma and impurity species. Within this fluid formulation, only $n_r$, is evolved, while the momentum and pitch-angle dynamics of REs are not explicitly resolved. As the RE fluid is not subject to resistive decay, it modifies Ohm's law and remains electromagnetically coupled to the background plasma. A RE seed with $j_{\mathrm{seed}}$, proportional to the pre-disruption plasma current density, $j_{p0}$, is introduced which later gets amplified during the CQ via the avalanche source.\\

The equation of RE density evolution is given by,
\begin{equation}
    \frac{\partial n_r}{\partial t}= \nabla.(D_{||,RE}\nabla_{||}n_r) + R[n_r,u]+2n_r\partial_zu+S_{AVAL}
    \label{eq:nr}
\end{equation}

The first term on the right-hand side of Eq.\eqref{eq:nr} describes RE transport along the field, where a very large $D_{\parallel,\mathrm{RE}}$ mimics RE advection at nearly the speed of light, but since explicitly modeling RE advection along magnetic field lines at approximately the speed of light is computationally expensive, its effect is approximated by employing a large RE parallel diffusion coefficient \cite{Bandaru2019, Bandaru2021}, $D_{||,\mathrm{RE}}=1.57\times10^{6}$ m$^{2}$ s$^{-1}$ which is true as long as the parallel loss time is much shorter than the VDE time for the 2D simulation, which would be the case in ITER. The second and third terms, $R[n_r,u]$ and $2n_r\partial_z u$, represent the $\mathbf{E}\times\mathbf{B}$ advection of REs by the plasma flow, with $u$ the electric potential, and the compressibility of this flow in toroidal geometry. The last term $S_{\mathrm{AVAL}}$ is the knock-on avalanche source, which is proportional to $n_r$. It includes enhanced critical field and the bound-electron targets provided by partially ionised impurities \cite{Hesslow2018, Hesslow2019}. The amplification of seed REs through large angle knock-on collisions (close coulomb interactions) is modeled using \cite{Rosenbluth1997},

\begin{equation}
S_{aval} \propto n_r \nu_{fp} \left( \frac{E_{||}}{E_c} - 1 \right) \frac{1}{\ln \Lambda}
\label{eq:source}
\end{equation}

where $\ln\Lambda$ is the Coulomb logarithm, Fokker-Planck collision frequency is $\nu_{fp} \propto {n_e^{tot}}/{n_e}$. where $n_e^{\mathrm{tot}} = n_e + n_e^{\mathrm{bound}}$ is the total electron density, equal to free electrons $n_e$ of the ionised plasma plus the electrons bound in partially ionised impurity species introduced by the injection. The bound electrons provide additional targets for knock-on collisions, so the ratio $n_e^{\mathrm{tot}}/n_e$ enhances the avalanche growth rate.

Simulations start from the equilibrium profiles and flux contours shown in Fig.~\ref{fig:ini_equilibrium}. The built-in free-boundary Grad--Shafranov solver provides an initial static equilibrium, which then evolves self-consistently
with the complete MHD equations.

In a real SPI-mitigated disruption, the TQ, the flattening of the current profile, and impurity assimilation may overlap in time. They are driven by 3D MHD activity, and whether that activity starts before the injected material reaches the core depends on the Ne/H mixture ratio \cite{Nardon2021, Bonfiglio2022}. This paper focuses on the CQ, so we do not resolve these 3D dynamics. Instead, we mimic the TQ with axisymmetric simulations, as done in \cite{Wang2025}, whose only purpose is to provide realistic initial conditions for the CQ. The TQ is split into separate consecutive steps because this is more numerically stable than treating them simultaneously. The order of these steps may differ from that of a real TQ, but this has little effect on the state of the plasma at the start of the CQ, and therefore on the RE avalanche studied here. Each simulation goes through five phases:

\begin{enumerate}
  \item \textbf{Equilibrium.} The initial equilibrium is established.
  \item \textbf{TQ1 (thermal quench).} The perpendicular heat diffusivity is artificially raised to $6000\,\mathrm{m^{2}\,s^{-1}}$. This cools the core
  from 5~keV to about 5.7~eV in a fraction of a ms.
  \item \textbf{TQ2 (current flattening).} A constant hyper-resistivity $\eta_{\mathrm{h}} = 1.12\times10^{-4}\,\Omega\,\mathrm{m^{3}}$ is added. It
  flattens the current density profile, mimicking the effect of magnetic stochasticity \cite{Nardon2023, Pusztai2022}.
  \item \textbf{IMP (impurity injection).} A Ne + H mixture is added on top of the initial H plasma, raising the density to the prescribed values.
  \item \textbf{CQ (current quench).} The plasma current decays on the resistive time scale $L/R_{\mathrm{p}}$. The electron temperature used in Spitzer's resistivity (which determines the resistance $R_{\mathrm{p}}$) is set by the balance between Ohmic heating and impurity radiation. Meanwhile, $I_{\mathrm{RE}}$ grows from a finite seed current through the avalanche mechanism whenever $E_{\parallel}/E_{\mathrm{c}}$ is large enough. As $I_{\mathrm{p}}$ decays, vertical control is lost and the plasma moves from an X-point to a limiter configuration once the last closed flux surface (LCFS) touches the wall.
\end{enumerate}

During the avalanche, RE transport uses the diffusion coefficients $D_{\parallel,\mathrm{RE}} = 1.57\times10^{6}\,\mathrm{m^{2}\,s^{-1}}$ and $D_{\perp,\mathrm{RE}} = 0.1\,\mathrm{m^{2}\,s^{-1}}$. To model RE beam deconfinement by strong stochasticity, $D_{\perp,\mathrm{RE}}$ is briefly raised to $2.5\times10^{3}\,\mathrm{m^{2}\,s^{-1}}$. Resetting it to the low value then represents the flux surfaces healing.

\vspace{1em} 
\subsection{Plasma Scenario}
\begin{figure}[H]
    \centering
    \begin{subfigure}{0.49\textwidth}
        \centering
        \includegraphics[width=\linewidth]{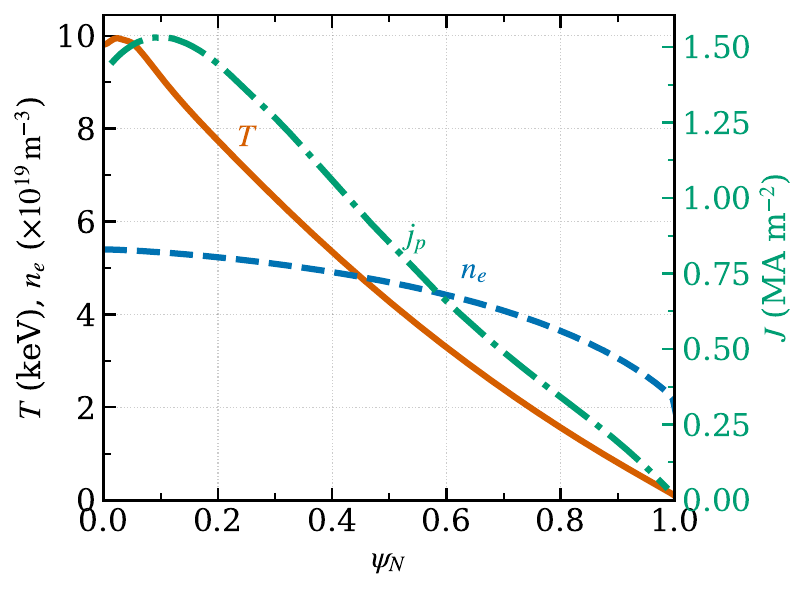}
        \label{fig:ini_prof}
    \end{subfigure}
    \hfill
    \begin{subfigure}{0.6\textwidth}
        \centering
        \includegraphics[width=\linewidth]{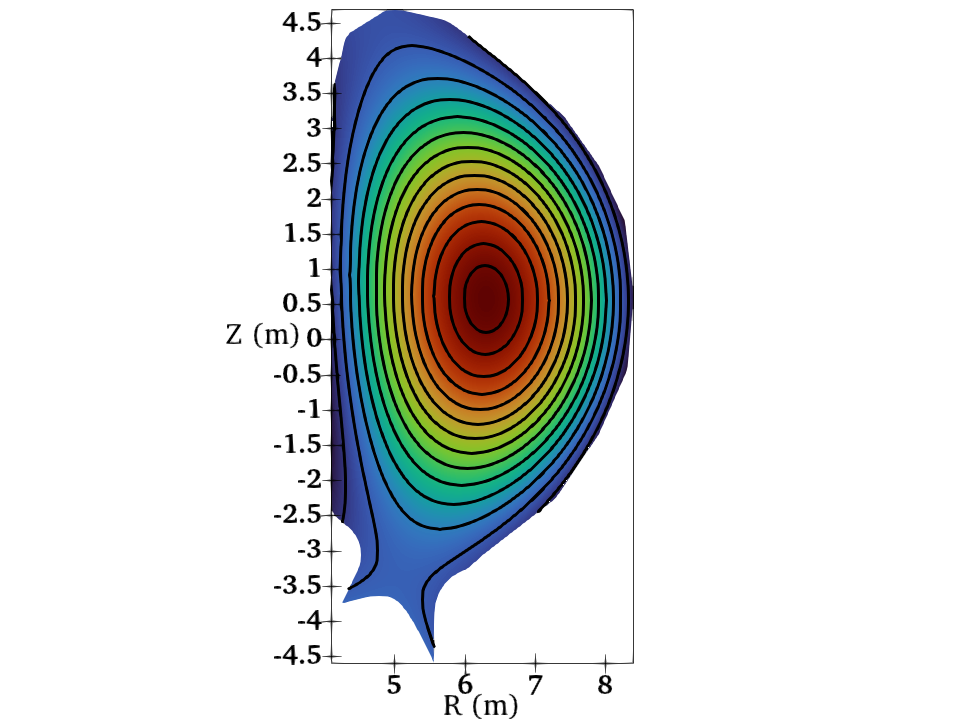}
        \label{fig:equi}
    \end{subfigure}

    \caption{(a) Initial equilibrium plasma profiles of total temperature $T$, plasma density $n_e$ and plasma current density ($j_p$) as a function of normalized poloidal magnetic flux $\Psi_N$, whereas (b) Computational domain of JOREK and initial equilibrium magnetic flux surfaces defined on poloidal plane.}
    \label{fig:ini_equilibrium}
\end{figure}

\noindent The pre-disruption ITER scenario considered in this study is based on CORSICA simulations \cite{Kim2018}. The initial equilibrium, shown in Fig.~\ref{fig:ini_equilibrium} (right), represents an L-mode H plasma with a central electron density $n_0=0.54\times10^{20}$ m$^{-3}$, central ion and electron temperatures $T_i=T_e=5$ keV, a central toroidal magnetic field $B_0=5.3$ T, and a plasma current $I_{p0}=15$ MA. The radial profiles of the electron density $n_e$, the total plasma temperature $T$, and the plasma current density $j_p$ are plotted as functions of the normalized poloidal flux $\psi_N$ in Fig.~\ref{fig:ini_equilibrium} (left). The elongated plasma is computed as a free-boundary equilibrium with a central safety factor $q_0=1$ and an edge safety factor $q_{95}\approx 2.92$. The disruption is initiated as an upward MD by applying a pair of antisymmetric perturbation currents, $I_{\mathrm{pert}}=\pm20$ kA, to the ITER VS3 vertical stabilization coils \cite{Gribov2015}, which destabilizes the plasma vertical position.\\
\vspace{1em} 

\vspace{1em}

\section{Results}

\subsection{Minimizing the avalanche gain in the absence of REs}

\noindent The effect of varying the Ne and H concentrations on the mitigation of an ITER plasma disruption and on the RE avalanche gain during the disruption is investigated. The simulations are initialised with a tiny, deliberately unrealistic RE seed, $I_{\mathrm{seed}}=1.5\times10^{-23}$ A, so that the maximum avalanche potential in the post-disruption induced electric field can be reached. The avalanche gain, defined by Eq.~\eqref{eq:gain_expression}, quantifies how strongly an initial RE seed is amplified during phase~5. Its maximum value, $G_{\mathrm{RE,M}}$, represents the largest RE amplification attainable within a given disruptive discharge. It depends only on the poloidal flux change and the plasma composition (injected Ne and H), and is independent of the initial RE seed. $G_{\mathrm{RE,M}}$ can be observed only for the avalanche of a tiny seed, for a finite seed, $I_{\mathrm{RE}}$ grows until it carries most of the plasma current, which reduces the parallel electric field towards $E_c^{\mathrm{eff}}$ and quenches the avalanche, so the measured gain remains below its potential value. We therefore prescribe the tiny seed mentioned above, for which $I_{\mathrm{RE}}$ does not saturate before $G_{\mathrm{RE,M}}$ reaches its maximum, following Wang \textit{et al.} \cite{Wang2025}.

\begin{figure}
    \centering
    \includegraphics[scale=0.5]{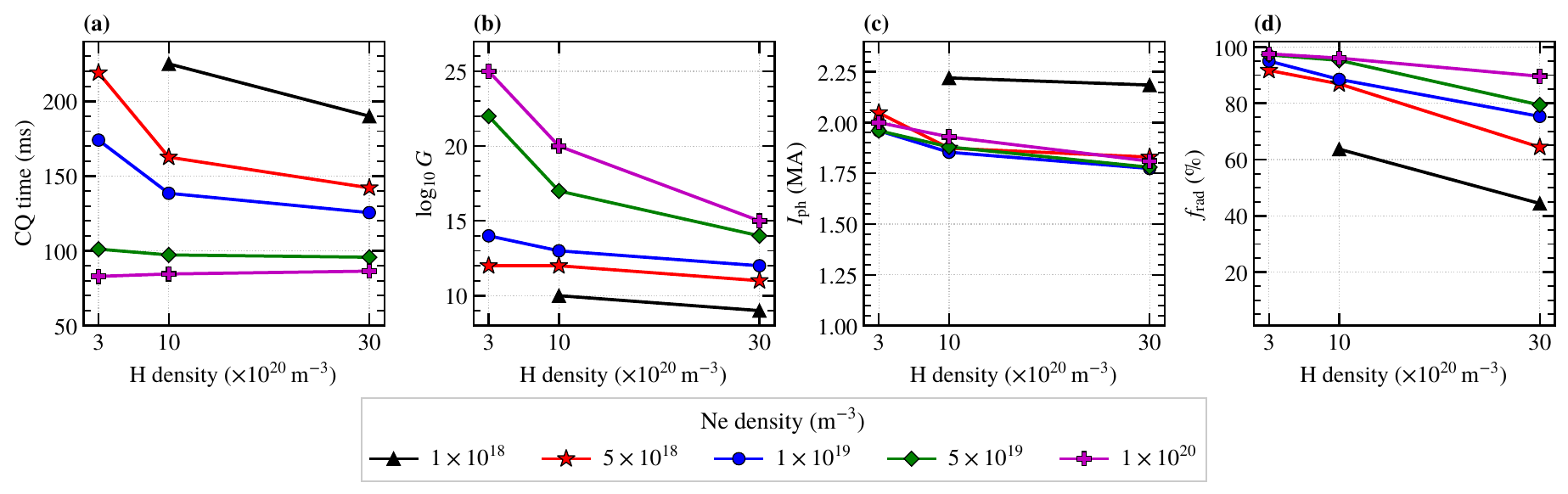}
    \caption{Comparison of important CQ featuring parameters with different Ne and H densities. (a) CQ duration is the time in which $I_p$ decays from 80\% to 20\% value of initial pre-disruptive value, (b) log of avalanche gain, (c) Peak value of poloidal halo currents in the surrounding structure when plasma scrapes off to wall during a VDE, (d) Radiated power fraction, a ratio of radiated power to input heating power.}
    \label{fig:Tr_vr}
\end{figure}

The MD mitigation simulations are performed for a scan of at least five Ne values and three H values. The aim is to explore a range of Ne \& H fractions to identify the optimal mitigation conditions within the ITER DMS, i.e. those that minimise the avalanche gain while providing effective EM and thermal load mitigation. Additional H is introduced to increase $E_c$ by contributing more free electrons, which ``dilute'' the bound electrons and thereby reduce the avalanche gain \cite{Vallhagen2024,Matsuyama2022}, as can be seen in Eq.~\ref{eq:source}. The key parameters examined are (i) the CQ duration over which $I_p$ decays (Fig.~\ref{fig:Tr_vr}\,(a)), (ii) the poloidal halo current (Fig.~\ref{fig:Tr_vr}\,(b)), which arises when the plasma is scraped off by the wall during its vertical motion and, if large, produces large halo forces on the surrounding conducting structures, (iii) the avalanche gain (Fig.~\ref{fig:Tr_vr}\,(c)), which, if it remains large, may lead to the formation of an RE beam that can severely damage the PFCs once it is de-confined, and (iv) the radiated energy fraction (Fig.~\ref{fig:Tr_vr}\,(d)), where a high value due to impurity injection signifies effective heat load mitigation. The strategy is to lower the Ne injection fraction, and hence the ratio $n_e^{\mathrm{tot}}/n_e$, in order to reduce the avalanche gain. The literature suggests that the gain grows exponentially with Ne, because at the low post-TQ temperatures the bound electrons of partially ionised species act as a large number of additional targets for knock-on collisions \cite{Hesslow2019, Vallhagen2024}. Higher H injection is therefore preferred, since it can suppress RE beam generation through collisions. Accordingly, the H density is varied from $3\times 10^{20}$ m$^{-3}$ to $1\times 10^{21}$ m$^{-3}$ and the Ne density from $1\times 10^{18}$ m$^{-3}$ to $1\times 10^{20}$ m$^{-3}$. These assimilated quantities are consistent with the ITER DMS injection capabilities. The Ne range is chosen to approach the CQ duration limits of 50 and 150 ms previously published in \cite{Lehnen2015}.

With higher H fractions and smaller Ne fractions, $I_p$ decays on a time scale of more than 150~ms, but the observed poloidal halo currents remain between 1.8 and 2.2~MA. This lies within the EM load category I--II transition range of the ITER EM loads database. Beyond a certain Ne quantity, the CQ duration depends weakly on the injected H, while the radiated energy fraction still decreases because the transport losses are set to increase with higher density. It has been observed that with higher Ne density, the avalanche gain increases because of the increase in the bound electrons from Ne, which contributes as expected. Within the scanned range of Ne and H values, the recommended target densities for the DMS would be $n_{\mathrm{H}} = 10^{21}\,\mathrm{m^{-3}}$ and $n_{\mathrm{Ne}} = 5\times10^{18}$ which seem a good compromise between the different mitigation functions because of acceptable poloidal halo currents,  consistent with previous DINA results \cite{Sugihara2007} and around 90\% of radiation fraction and minimized avalanche gain.

\end{multicols}

\begin{multicols}{2}
\subsection{Tolerable RE Seed for 15 MA / 5.3 T ITER Plasma Scenario}
\begin{figure}
    \centering
    \includegraphics[width=0.8\linewidth]{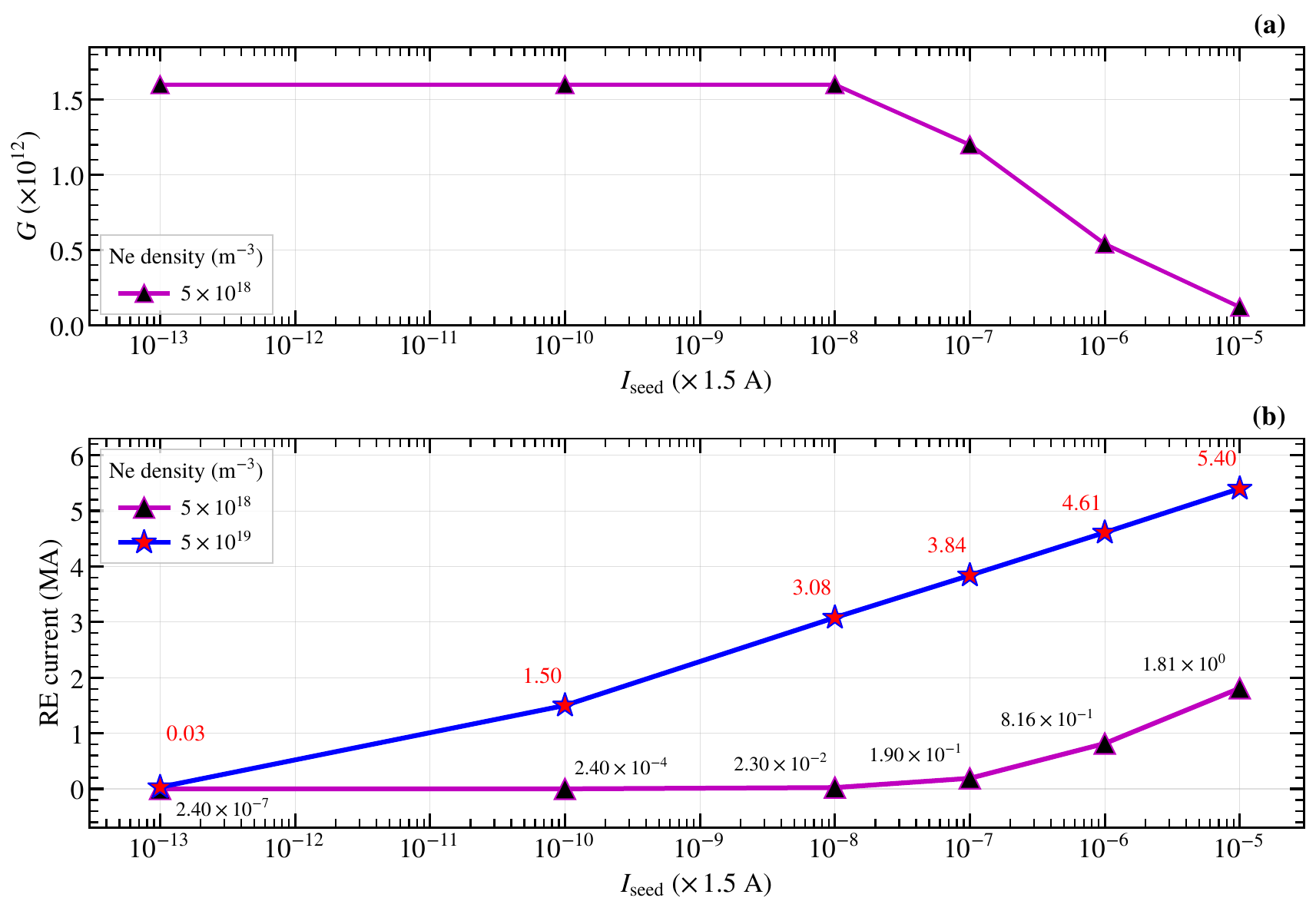}
     \caption{(a) Scan for avalanche gain varying with different initial RE I$_{seed}$ values for initial 15 MA ITER plasma current scenario for the case of lower Ne of $5\times10^{18} m^{-3}$. The gain for lower initial seed values saturates and reduces with a threshold value of seed indicating avalanche of RE beam and (b) comparison of tolerable RE seed by estimating RE current generated with initial seed values for both the Ne fractions.}
    \label{fig:gain15}
\end{figure}

\noindent Figure~\ref{fig:gain15} presents the dependence of the global avalanche gain on the initial RE seed for the 15 MA plasma current scenario of ITER, for two Ne injection densities and a fixed H injection density of $1\times10^{21}$ m$^{-3}$. The aim is to identify the tolerable RE seed by estimating $I_{\mathrm{RE}}$ for each case. For very tiny seeds ($< 0.015\,\mu$A), the maximum gain converges irrespective of the Ne injection density, whereas above this value the gain decreases, signifying that $I_{\mathrm{RE}}$ saturates into a beam. The maximum avalanche gain is therefore meaningful only for tiny seeds. For larger seeds, the energy conservation constraint ($I_p$ cannot rise beyond its initial value of 15 MA) impedes further avalanche growth, which renders the avalanche gain definition meaningless at high RE seeds.

By comparison, very high RE beam currents are observed for the higher Ne injection density of $5\times10^{19}$ m$^{-3}$, even for very tiny seeds. The typically considered tolerable $I_{\mathrm{RE}}$ in ITER ($150$ kA) \cite{MLehnen2021} corresponds to an RE seed of $I_{\mathrm{seed}}=0.15\,\mu\mathrm{A}=1.5\times10^{-7}$ A for the $5\times10^{18}$ m$^{-3}$ Ne case,which is consistent with the recent DREAM simulations of ITER reported by Votta \textit{et al.} \cite{Lorenzo2026}, including the scrape-off effect due to the VDE.
\end{multicols}

\begin{figure}
    \centering
    \includegraphics[width=0.65\linewidth]{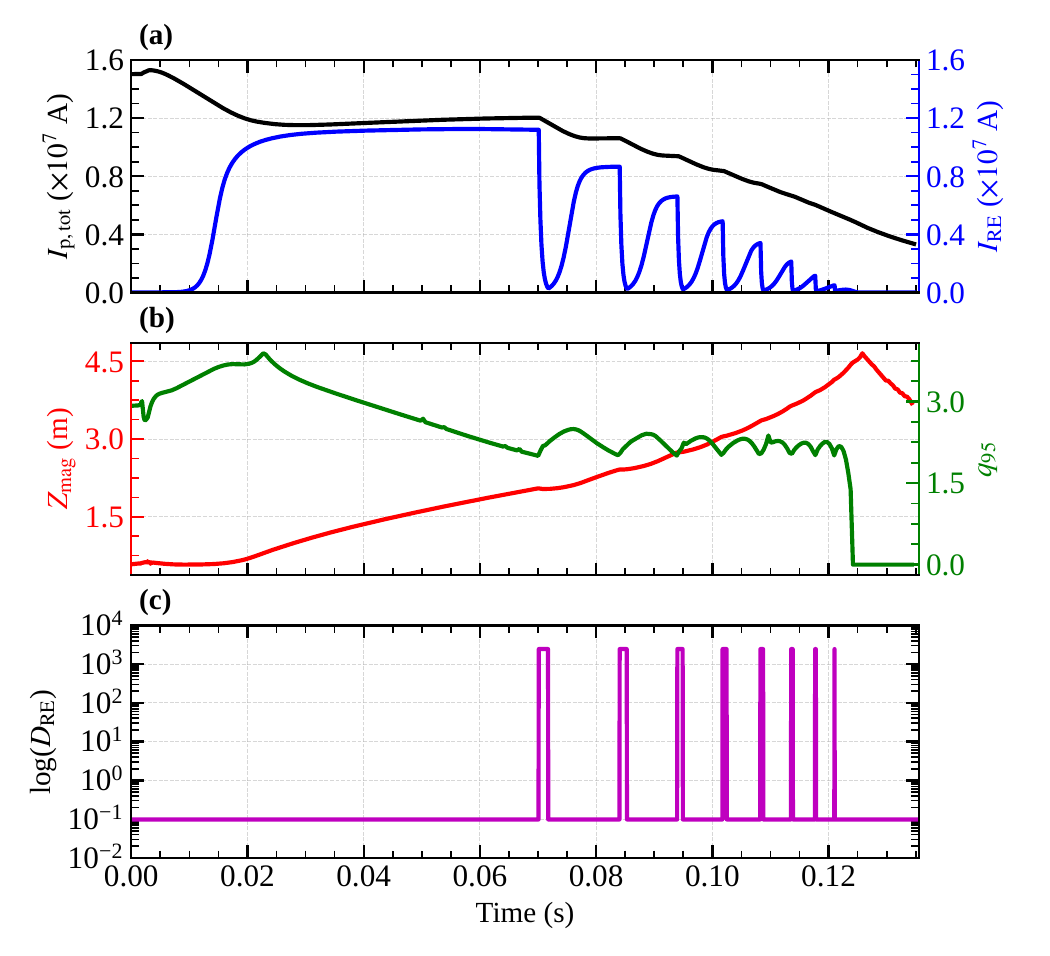}
    \caption{Cycles of RE beam termination and re-formation during the CQ in the termination-and-regeneration scheme. (a) Plasma current $I_{\mathrm{p}}$ (black, left axis) and RE current $I_{\mathrm{RE}}$ (red, right axis). After the initial avalanche, $I_{\mathrm{RE}}$ forms a plateau of about $1.1\times10^{7}$~A, which carries almost all of $I_{\mathrm{p}}$. Starting at $t\approx0.07$~s, $I_{\mathrm{RE}}$ drops abruptly in each termination and then regrows by the avalanche mechanism, with a smaller peak value in each cycle, while $I_{\mathrm{p}}$ decays in steps. (b) Vertical position of the magnetic axis $Z_{\mathrm{mag}}$ (red, left axis) and edge safety factor $q_{95}$ (green, right axis). $Z_{\mathrm{mag}}$ increases steadily as the plasma drifts upward, while $q_{95}$ decreases to about 2 and then oscillates around that value during the termination--regeneration cycles; its drop to zero at the end marks the loss of the plasma current. (c) RE perpendicular transport coefficient $D_{\mathrm{RE}}$ in log scale, which is raised for a short time at each termination, to mimic RE de-confinement by strong stochasticity, and reset to its low value afterwards, representing the healing of the flux surfaces.}
    \label{fig:Ip_Ire_Zmag}
\end{figure}

\begin{figure}
    \centering
    \includegraphics[width=0.55\linewidth]{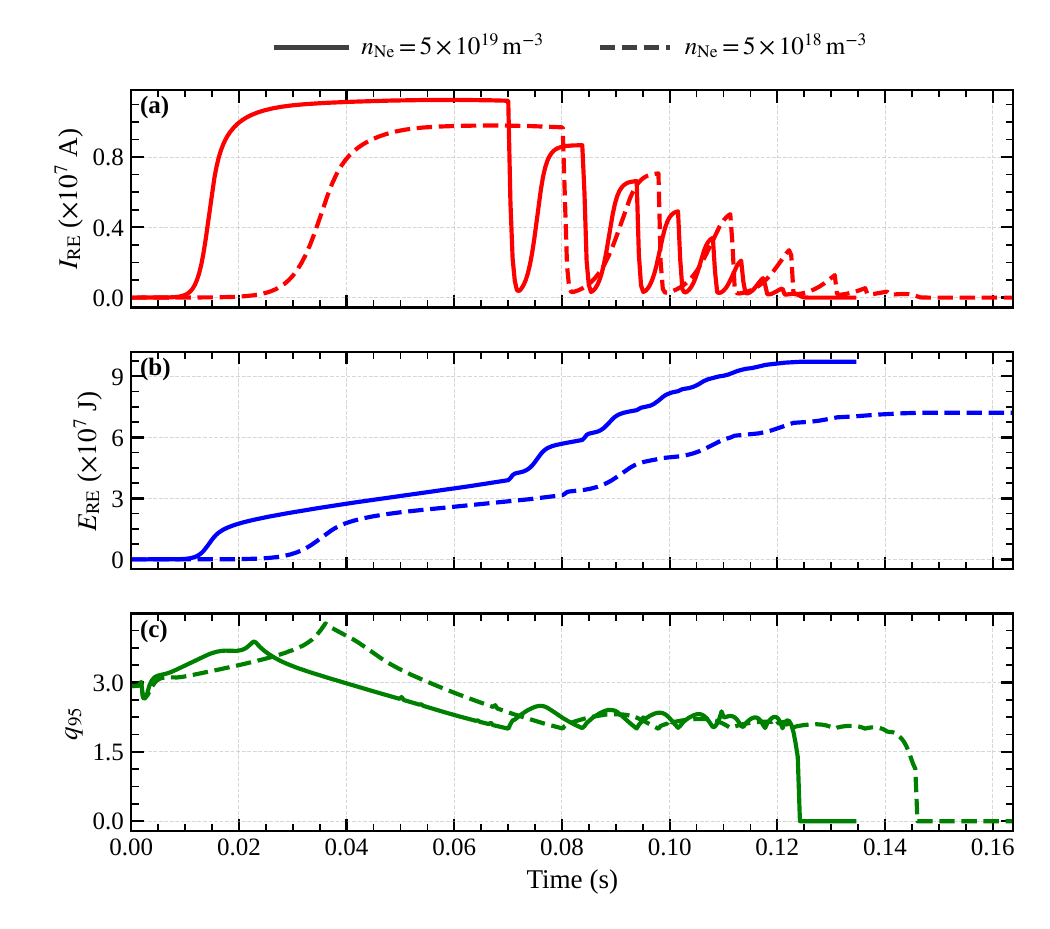}
    \caption{Multiple terminations and re-generations of RE beam for a fixed PTC of 350 kA case for both the chosen Ne densities where solid line is for higher Ne and dashed line is for lower Ne fractions. Evolution of (a) RE current in form of terminations and re-generations, (b) Total magnetic energy channeled to RE beam during the whole event, (c) safety factor starting with 2.92 at t=0}
    \label{fig:termination_comparison}
\end{figure}

\begin{multicols}{2}
\subsection{RE de-confinement model and energy balance}
In this section, we repeat the simulation of the mitigated disruption with RE generation using a non-mitigated seed of $I_{\mathrm{seed}}=0.15$ kA, which leads to $I_{RE}$ of level of 10 MA, which is usually taken as a worst case of RE beam generation at ITER. This allows us to study the avalanche generation of the RE beam and its de-confinement physics in detail, in order to understand the magnetic-to-kinetic energy conversion and the dissipation of RE kinetic energy onto the wall. During the CQ phase of the simulation, the avalanche source is switched on for the electrons to avalanche and RE beams of 11.2~MA and 9.8~MA are generated for Ne injections of $5\times10^{19}~m^{-3}$ and $5\times10^{18}~m^{-3}$, respectively, keeping a fixed H injection of $1\times10^{21}~m^{-3}$. Unlike the ohmic current, the $I_{RE}$ does not decay resistively, instead, its decay depends on  scrape-off loses or MHD driven losses. Since $I_{RE}$ carries most of the plasma current that does not decay resistively, the VDE shrinks the current channel and naturally drops $q_{95}$. This causes MHD instabilities like external kink mode that cause the magnetic field lines to become stochastic, as growing modes lead to overlapping of magnetic surfaces and the formation of magnetic islands. If the growth continues, the field lines become open, leading to the prompt loss of the REs. This termination exists only in 3D, whereas in 2D stochastic fields are forbidden, since field lines cannot cross except at X-points. Following the magnetic field lines that terminate on the wall, the REs are lost. In the simulations, $I_{RE}$ is not allowed to decay completely, rather, the losses are de-activated once the $I_{RE}$ decays below a given value, which is the imposed post-termination current (PTC). Simulations of RE beam termination have been performed with a fixed PTC of 350~kA (estimated from 3D simulations by Bandaru~\textit{et al.}~\cite{Bandaru2024}), as presented in subsection~3.3.1, and with a $I_{RE}$-dependent PTC defined as a small fraction (in percentage) of the previous peak $I_{RE}$ value, as presented in subsection~3.3.2. As opposed to previous axisymmetric works, we account for the termination events caused by external kink modes by increasing the $D_{RE}^{\perp}$ to a very high value in the fluid model starting at $q_{95}=2$, during vertical movement of plasma as represented in Fig~\ref{fig:Ip_Ire_Zmag} part (b) and (c). The $D_{RE}^{\perp}$ is chosen in accordance with de-confinement time $\tau_d = 0.54$ ms, guided by the 3D ITER results obtained by Bandaru \textit{et al.}~\cite{Bandaru2024}. This value follows the inverse scaling of the de-confinement time with the RE perpendicular diffusion coefficient, $\tau_d \propto 1/D_{RE}^{\perp}$. Post-termination, $D_{RE}^{\perp}$ restored back to lower value of $0.1 m^2s^{-1}$ for RE beam to regenerate again via avalanche and $q_{95}$ increases till it again reaches 2 to trigger next termination event within the same discharge, and this cycle of termination-reformation is shown in Fig. \ref{fig:Ip_Ire_Zmag}.

REs gain energy by being accelerated in the presence of a parallel electric field and can extract a large fraction of the magnetic energy stored by the beam \cite{alberto2011}. It is therefore important to estimate how much of the magnetic energy converted into RE kinetic energy is deposited on the wall by RE impact, and how much is lost through other channels, such as radiation. The energy loss can occur via Bremsstrahlung radiation, collisional drag, and synchrotron radiation, all being energy dependent and since we don't track the energy distribution of the REs, hence, it is difficult to comment on which RE energy is dissipated before wall impact. Nevertheless, it is still possible to do an indirect rough estimate of loss of RE energy using the effective critical electric field ($E_c^{\mathrm{eff}}$), computed within the model at each time step iteratively using the Newton-Raphson method. This is possible because the analytical model for $E_c^{\mathrm{eff}}$, derived by Hesslow~\textit{et al.}~\cite{Hesslow2018} which has been implemented in the RE fluid model of JOREK, already accounts for the energy loss mechanisms, and assumes the momentum at which REs are in equilibrium with decelerating forces.

To analyze the energy balance during both the avalanche generation and termination phases of the RE beam, we solve the parallel momentum balance equation and integrate after multiplying by the velocity moment $v$, in order to calculate the kinetic energy carried by the REs that is dissipated to the wall via scrape-off and final loss \cite{Bandaru2025}.

\begin{equation}
    \frac{dp_{||}}{dt}=-en_r E_{||}-F_{drag}
\end{equation}


\begin{equation}
    W^{RE}_{wall}=W^{RE}_{tot} - W^{RE}_{rad}
    \label{eq:ene_bal}
\end{equation}

\hspace{1cm} where, 
\begin{equation}
    W_{tot}^{RE}=\int J_{RE,||}E_{||}dVdt
\end{equation}
\hspace{2cm} and 
\begin{equation}
    W_{rad}^{RE}=-\int J_{RE,||} E_c^{eff}dVdt
\end{equation}

\noindent {where $F_{drag}=-en_r E_c^{eff}$, the first term on the LHS of Eq.\eqref{eq:ene_bal} is the total poloidal magnetic energy channeled into the REs (due to the accelerated motion of the electrons), and the second term is the energy required to sustain $I_{RE}$. The total energy channeled into the REs is ultimately lost on the PFCs via collisions and radiation.}

\subsubsection{RE termination-reformation cycles results} 
We study the effect of a constant and a varying PTC on the termination and subsequent reformation cycles within a discharge. In Fig.~\ref{fig:termination_comparison}, plot (a) shows the RE avalanche, the termination, and the subsequent re-avalanche caused by the regeneration of flux surfaces following the de-confinement of a beam. Plot (b) shows $W_{\mathrm{tot}}^{\mathrm{RE}}$ for both Ne values, while plot (c) shows the value of $q_{95}$, which rises again above 2 as $I_{\mathrm{RE}}$ drops to the predefined fixed PTC of 350 kA. This allows another beam to re-avalanche to a high RE peak current, which is smaller than that of the previous avalanche. The peak $I_{\mathrm{RE}}$ of each successive re-avalanche decreases roughly geometrically, even for the same $I_{\mathrm{seed}}$ (limited by the fixed PTC), because the avalanche at a lower $I_p$ is weaker and cannot regenerate a beam with $I_{\mathrm{RE}}$ exceeding the $I_p$ value at the start of that avalanche, as this would violate energy conservation. It is also noticeable that the higher Ne density not only enhances the avalanche growth rate but also increases collisional dissipation, such that the CQ duration required to complete the whole termination sequence is shortened to $\sim$0.125 s for the higher Ne density, compared with $\sim$0.150 s for the lower one. We observe multiple re-avalanches, each followed by a termination in which a fraction of the energy is lost, until the magnetic energy decays completely.

\begin{figure}[H]
    \centering
    \begin{subfigure}{0.3\textwidth}
        \centering
        \includegraphics[width=\linewidth]{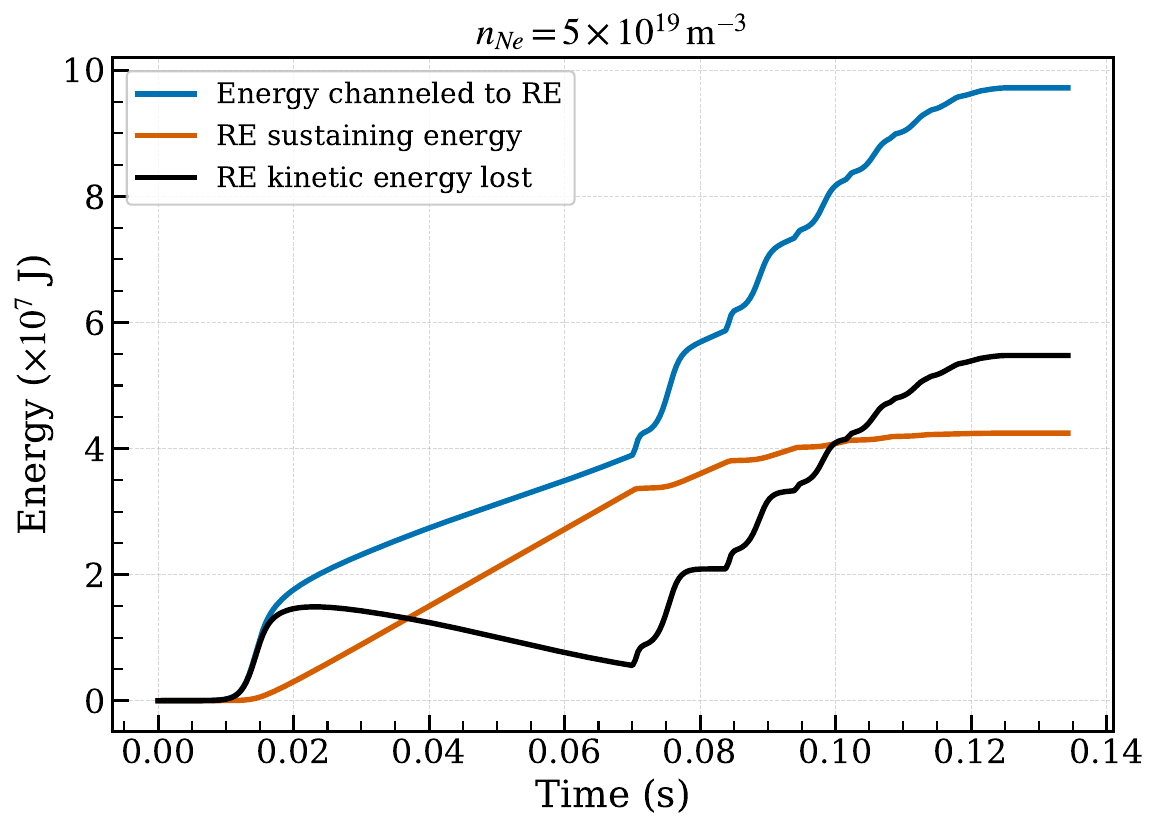}
        \caption{Lower Ne concentration ($5\times10^{19}\,\mathrm{m}^{-3}$)}
        \label{fig:dissi19}
    \end{subfigure}
    \hfill
    \begin{subfigure}{0.3\textwidth}
        \centering
        \includegraphics[width=\linewidth]{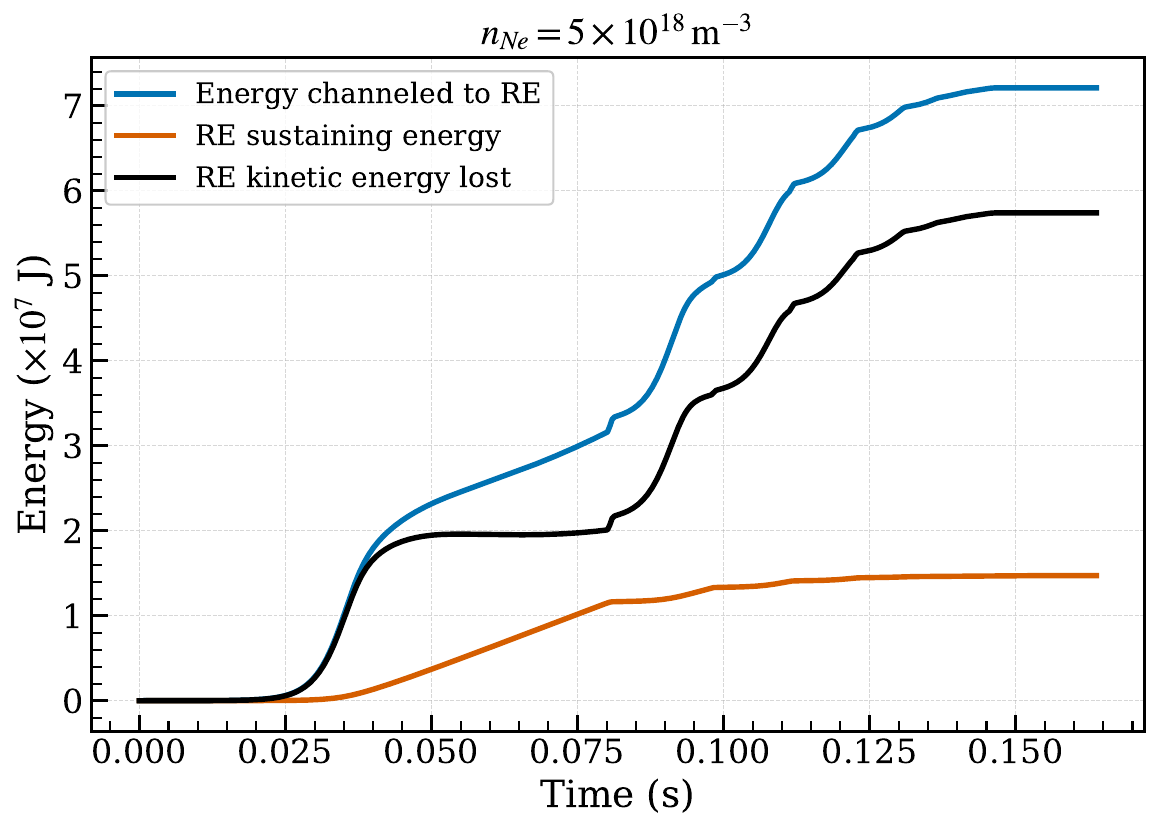}
        \caption{Higher Ne concentration ($5\times10^{18}\,\mathrm{m}^{-3}$)}
        \label{fig:dissi18}
    \end{subfigure}

    \caption{Cumulative poloidal magnetic energy that is channeled (red lines) to REs and the part that is dissipated by REs via collisions and Bremsstrahlung (black lines), whereas remaining left is the sustaining energy for REs (orange lines) in different injection scenarios.}
    \label{fig:dissi_comparison}
\end{figure}

\begin{figure}[H]
    \centering
    \begin{subfigure}{0.4\textwidth}
        \centering
        \includegraphics[width=\linewidth]{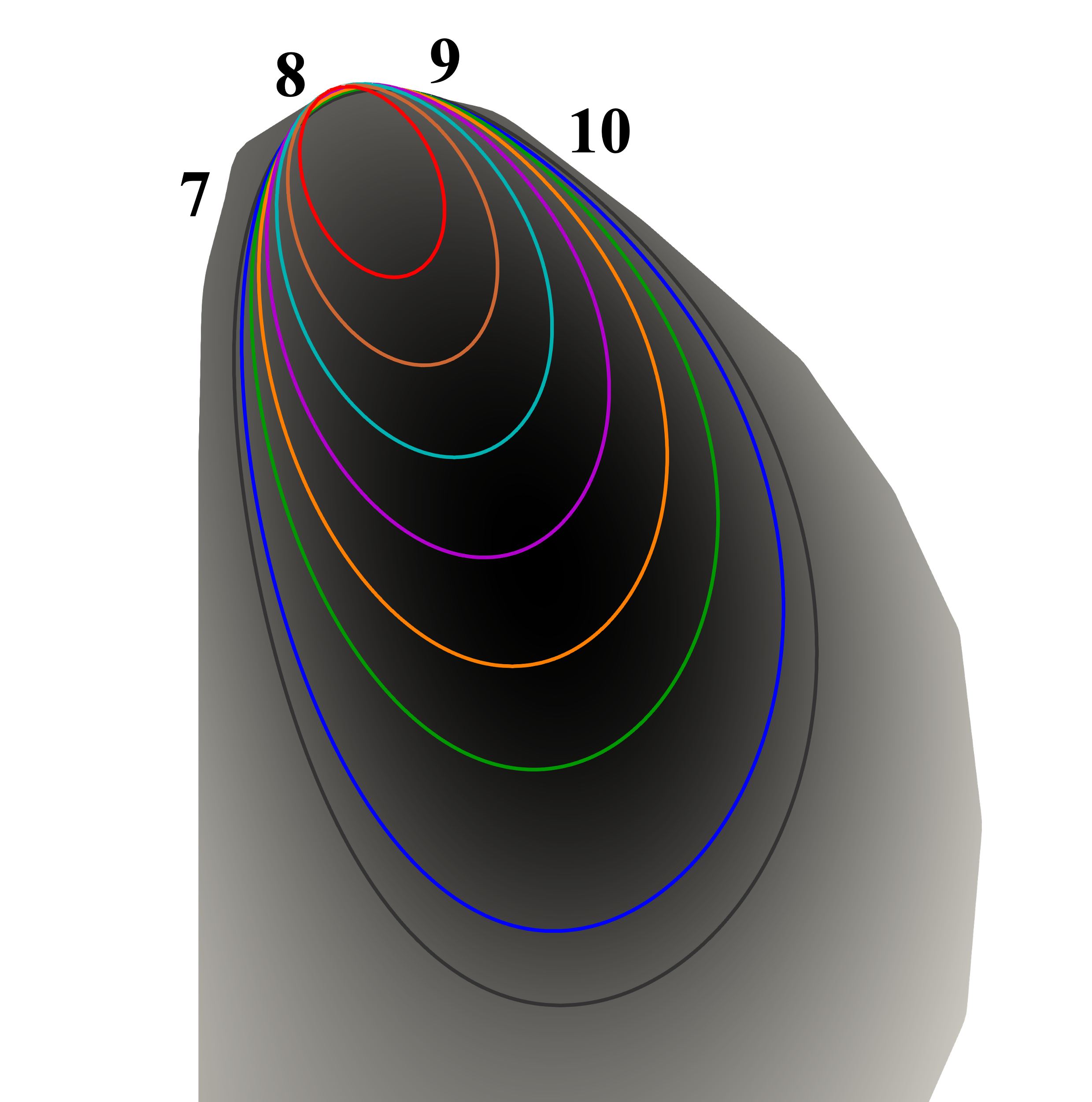}
        \caption{}
        \label{fig:not19}
    \end{subfigure}
    \hfill
    \begin{subfigure}{0.4\textwidth}
        \centering
        \includegraphics[width=\linewidth]{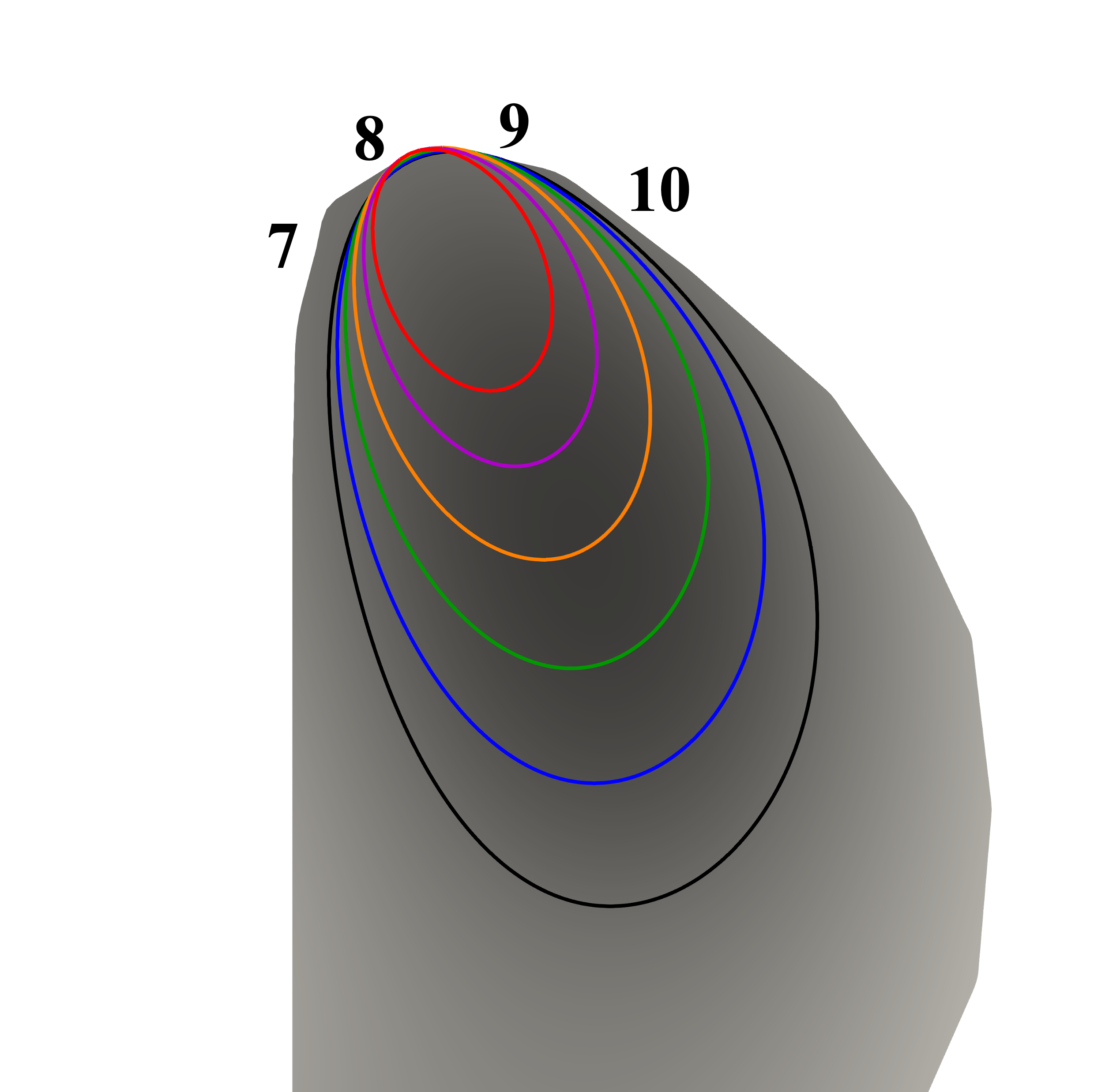}
        \caption{}
        \label{fig:not18}
    \end{subfigure}
    \caption{Last closed flux surface (LCFS) at each RE beam termination, just before de-confinement, during the upward VDE, for injected Ne densities of (a) $5\times10^{19}\,\mathrm{m^{-3}}$ and (b) $5\times10^{18}\,\mathrm{m^{-3}}$. Each contour corresponds to one avalanche–termination cycle, from the first (black) to the last significant one (red). The ITER first-wall panels are labeled, and RE impact is concentrated on panels 8 and 9.}
    \label{fig:noterm}
\end{figure}

The channeling of magnetic energy to REs takes place in two distinct ways, as can be seen in Fig.~\ref{fig:termination_comparison}, (i) a fast channeling during RE reformation, i.e. the re-avalanche phase, when $I_{\mathrm{RE}}$ rises rapidly and a large part of the available magnetic energy is converted into RE energy; and (ii) a slow channeling during the scrape-off losses at nearly constant $I_{\mathrm{RE}}$, when the energy continuously supplied to the beam balances the RE energy lost to the wall. The total RE energy balance for the two different Ne injection cases is plotted in Fig.~\ref{fig:dissi_comparison}. Although more energy is channeled into REs in the high-Ne case (98 vs 72 MJ), the estimated RE energy deposited on the wall is similar in both cases (54--56 MJ), because the additional Ne enhances collisional dissipation. The number of terminations, i.e. re-avalanche events, however, differs between the two cases: it is limited to 6 for the lower Ne injection, compared with 8 for the higher Ne injection. To identify where the RE beam deposits its energy, we examine the impact location in terms of the ITER first-wall (FW) panels. Figs.~\ref{fig:not19} and~\ref{fig:not18} show the LCFS at each termination event, just before de-confinement, as the plasma moves upward during the VDE, for both Ne injection cases. In both cases, the impact is expected mainly on FW panels 8 and 9.

\end{multicols}

\begin{figure}[h]
    \centering
    \includegraphics[width=1.0\linewidth]{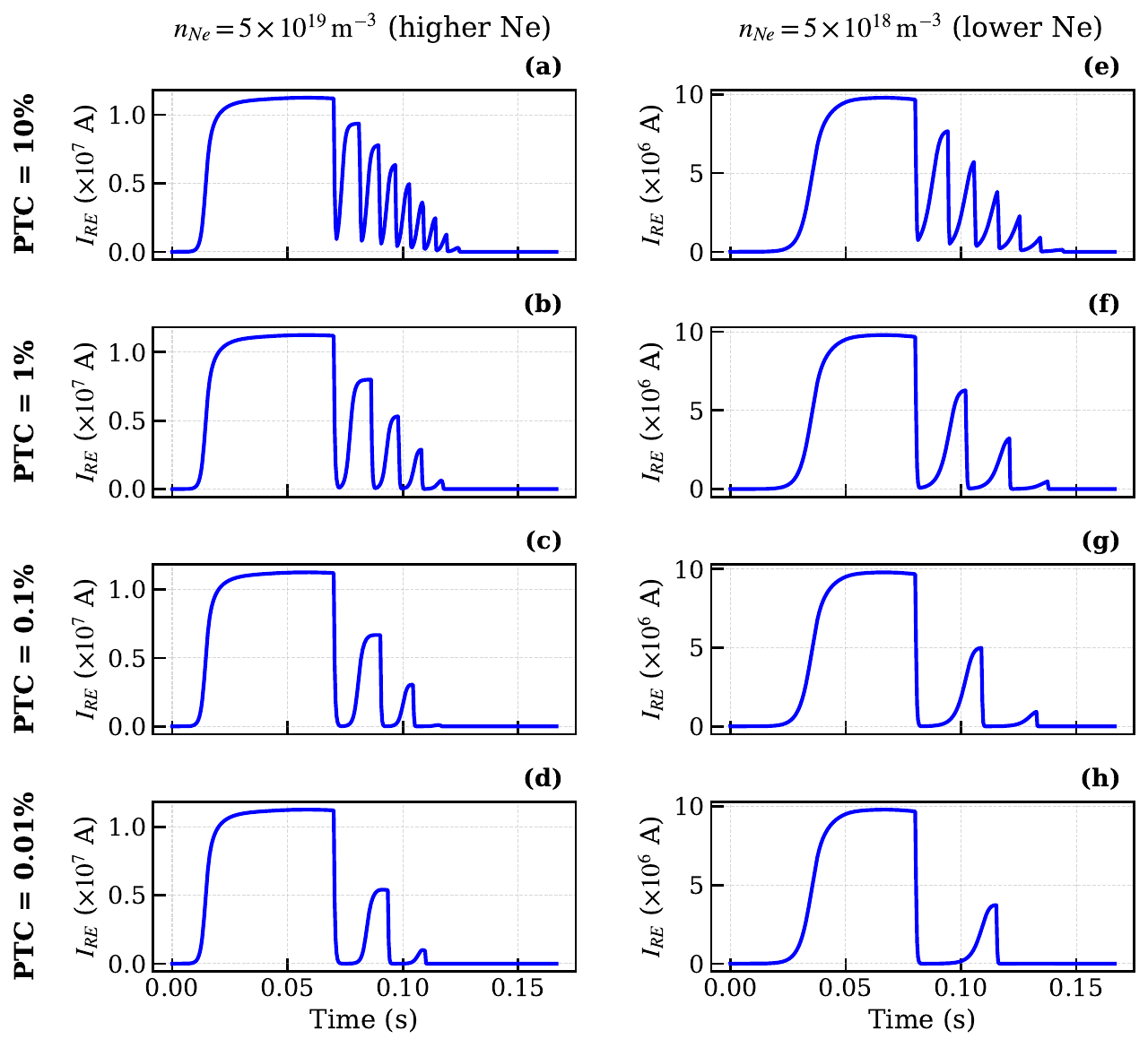}
    \caption{Time evolution of $I_{RE}$ for varying PTC fractions. A significant reduction in termination and re-generation cycles with PTC fractions.}
    \label{fig:PTC_vary}
\end{figure}

\begin{figure}[h]
    \centering
    \includegraphics[width=0.9\linewidth]{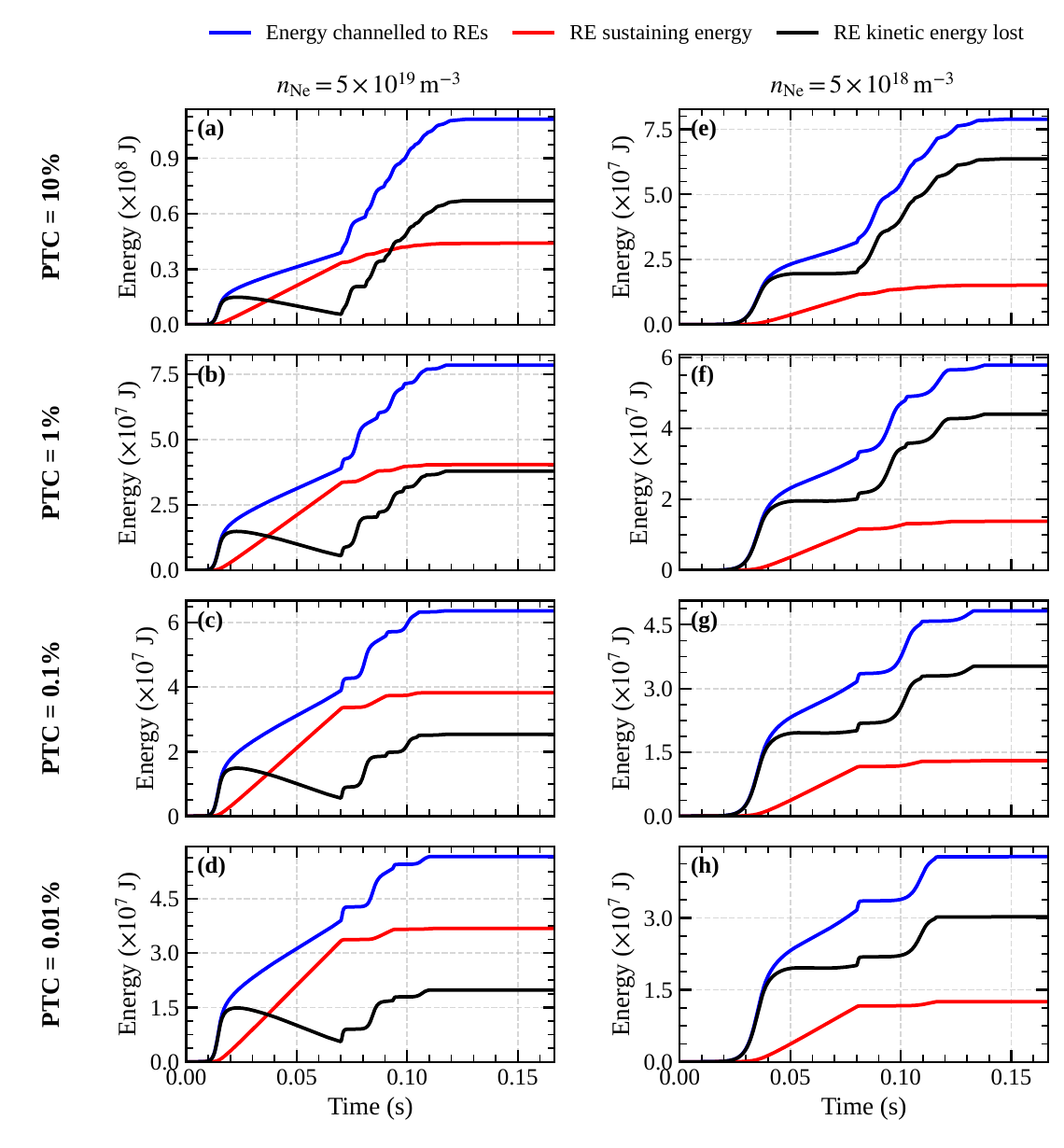}
    \caption{Comparison of cumulative poloidal magnetic energy that is channeled (red lines) to REs and the part that is dissipated by REs via collisions and Bremsstrahlung (black lines), whereas remaining left is the sustaining energy for REs (orange lines) in different injection scenarios (a) - (d) for higher Ne while (e) - (h) for lower Ne, shown for various considered PTC fractions.}
    \label{fig:RE_vary}
\end{figure}

\begin{multicols}{2}

\subsubsection{Dependence of post-termination RE seed on magnetic energy conversion}
As discussed in detail in the previous section, choosing a fixed PTC is somewhat arbitrary, since it does not scale with the different $I_{RE}$ peak values reached in the two cases (11.2~MA and 9.8~MA for $5\times10^{19}\,\mathrm{m^{-3}}$ and $5\times10^{18}\,\mathrm{m^{-3}}$, respectively). For a more realistic and physically consistent interpretation of RE beam termination, the residual current after termination should scale with the current present at the onset of termination, rather than being fixed. The reduced PTC fraction as seen in Fig.\ref{fig:PTC_vary} leaves progressively less residual current available to seed the next re-avalanche i.e, the 10\% case exhibits numerous termination-reformation cycles, whereas smaller PTC fractions produce fewer and progressively weaker re-avalanche cycles before the current fully decays. For a given PTC percentage, the number of re-avalanche cycles and the total decay time differ slightly between the $5\times10^{19}\,\mathrm{m^{-3}}$ and $5\times10^{18}\,\mathrm{m^{-3}}$ cases, indicating a weaker dependence of PTC fraction with impurity densities. The re-avalanche of the RE beam also slows down with decreasing PTC fraction following the first termination triggered by the MHD limit described in Section~3.2.

\noindent We next analyze the energy deposition and conversion for these varying-PTC cases, which lead to a significant reduction in re-avalanche activity and thereby contribute to FW mitigation. Figure~\ref{fig:RE_vary} shows that a smaller PTC substantially reduces both the number of terminations and the energy channeled to the REs via $E_{||}$, with the maximum energy channeled ranging between $40-80$~MJ and $55-120$~MJ for $5\times10^{19}\,\mathrm{m^{-3}}$ and $5\times10^{18}\,\mathrm{m^{-3}}$ Ne cases. Also, the net RE kinetic energy impacting the wall ($W_{wall}^{RE}$) left to REs at the end of the termination reduces with PTC lower fractions. Comparing the earlier fixed-PTC simulation ($350$~kA $= 3.5\times10^5$~A) with the $1\%$ PTC case ($100$~kA $= 1\times10^5$~A, of a similar order) reveals a reduction of 2--3 re-avalanche events, along with a corresponding reduction in the magnetic-to-kinetic energy conversion by 20 \%.

\begin{figure}[H]
    \centering
    \includegraphics[width=1.0\linewidth]{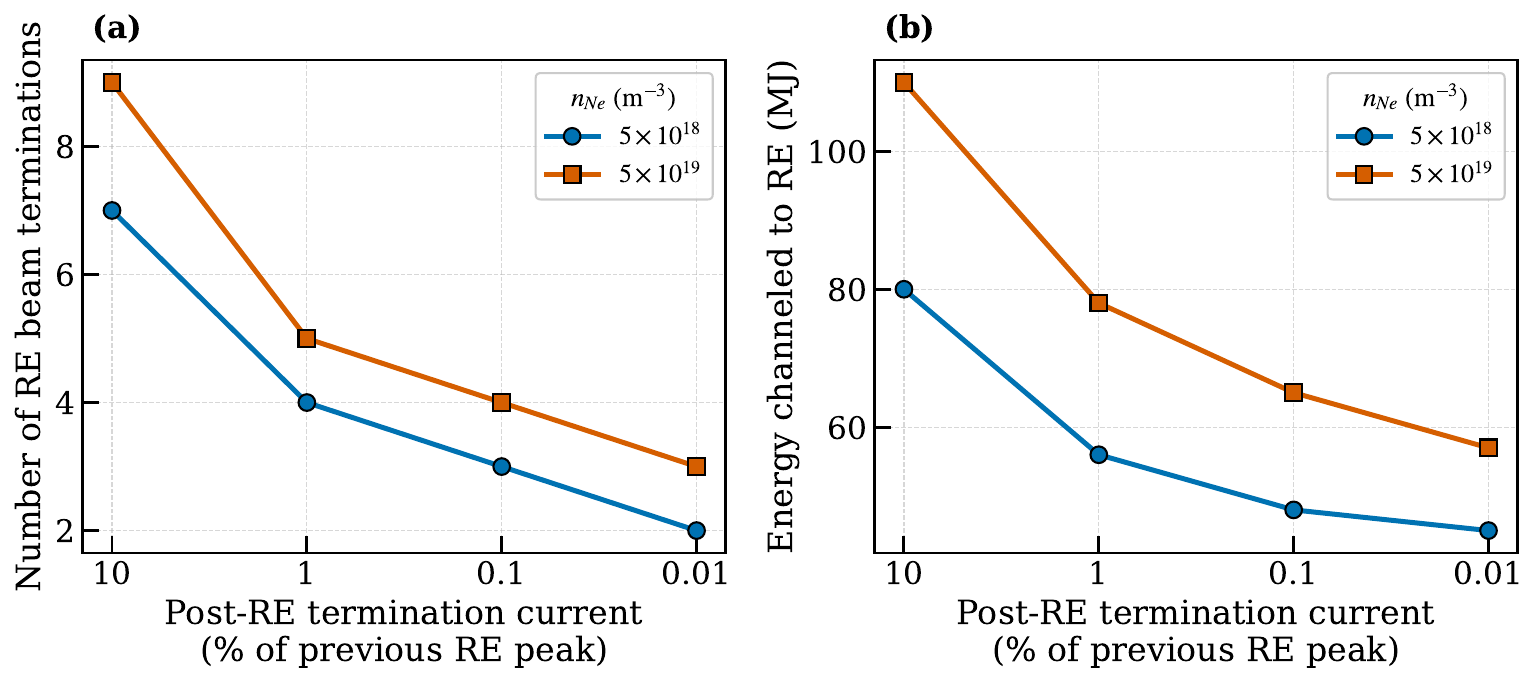}
    \caption{Effect of varying PTC on RE termination dynamics. Ne plays a significantly relevant role in defining the overall outcome of effect of termination on wall (a) for chosen Ne, lesser number of terminations or re-avalanche of beam is predicted and (b) almost the similar trend is observed for energy channeled to RE for varying PTC(\%)}
    \label{fig:comp}
\end{figure}

In Fig.~\ref{fig:RE_vary}, the black curve (RE kinetic energy lost) rises in discrete steps, each corresponding to an individual termination or re-avalanche event, consistent with the termination counts reported in Fig.~\ref{fig:comp}. The plateau level of the red curve (RE sustaining energy) likewise decreases with decreasing PTC fraction, reflecting the correspondingly smaller residual $I_{RE}$ left after each termination, in agreement with the energy-balance formulation of Eq.\eqref{eq:ene_bal}. The total energy channeled to the REs (red curve) decreases monotonically as the PTC fraction is reduced, dropping by roughly a factor of two between the 10\% and 0.01\% cases for both Ne densities; this trend is quantified further in Fig.~\ref{fig:comp}, where both the termination count and the total channeled energy decrease sharply between 10\% and 1\% PTC but flatten between 0.1\% and 0.01\%, indicating diminishing returns from further reducing the PTC fraction. At every PTC value, the higher Ne density case ($5\times10^{19}\,\mathrm{m}^{-3}$) consistently shows both a higher termination count and greater energy channeled to the REs than the lower density case ($5\times10^{18}\,\mathrm{m}^{-3}$), reaffirming that a higher impurity density enhances avalanche strength across the full PTC parameter scan.

\subsection{Impact of choice of $q_{95}$ on energy conversion for REs}

\begin{figure}[H]
    \centering
    \includegraphics[width=0.7\linewidth]{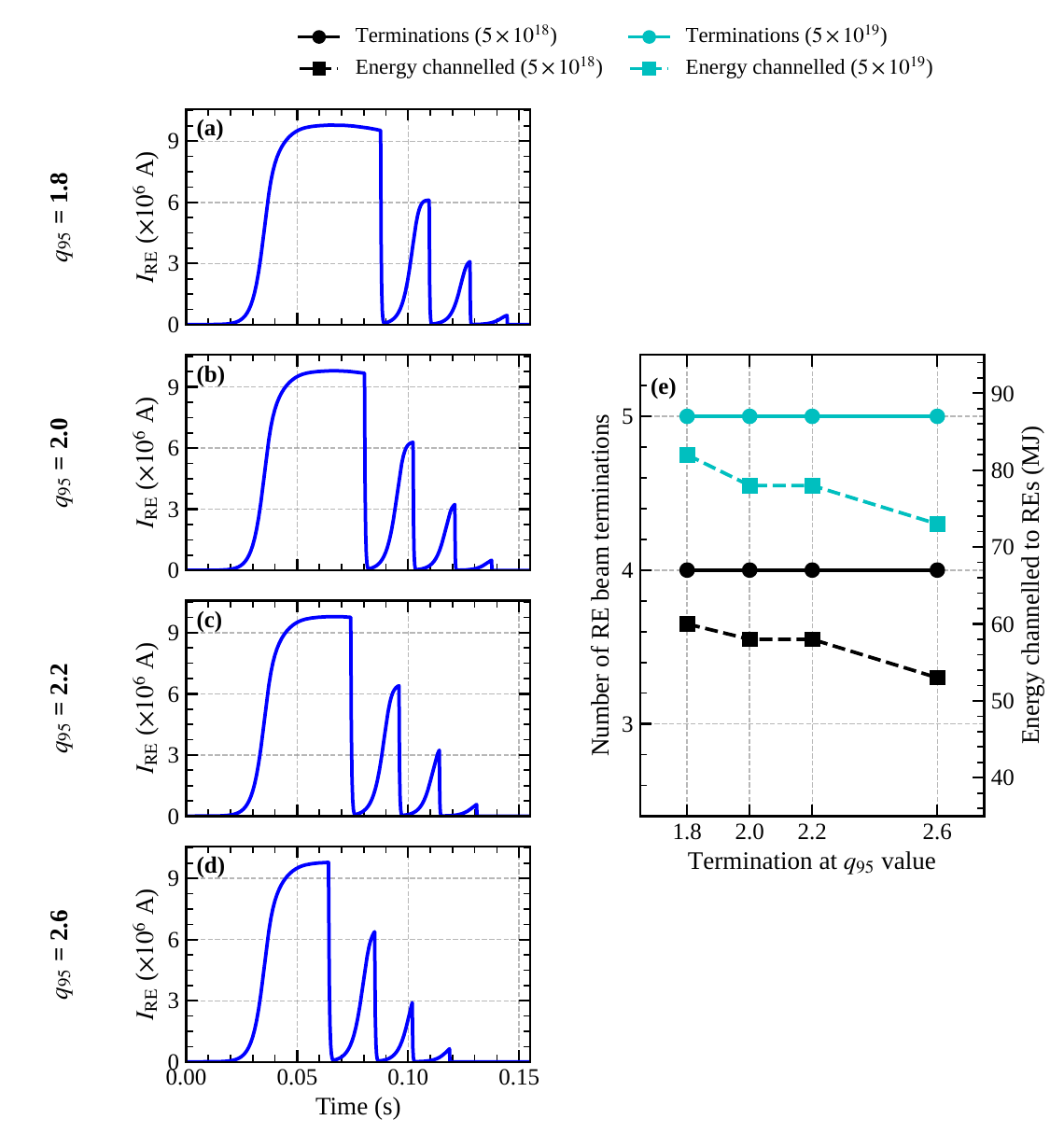}
    \caption{Dependence of the RE beam evolution on the $q_{95}$ value at which the beam is terminated. (a)--(d) Time evolution of the RE current $I_{\mathrm{RE}}$ for terminations triggered at $q_{95}=1.8$, 2.0, 2.2 and 2.6, respectively, for a Ne density of $n_{\mathrm{Ne}}=5\times10^{18}\,\mathrm{m^{-3}}$. In each case the first avalanche builds up $I_{\mathrm{RE}}$ to about 10~MA, after which the beam is terminated and followed by a sequence of weaker termination--regeneration cycles. (e) Number of RE beam terminations (solid lines, left axis) and energy channeled to REs (dashed lines, right axis) as a function of the termination $q_{95}$ value, for $n_{\mathrm{Ne}}=5\times10^{18}\,\mathrm{m^{-3}}$ (black) and $5\times10^{19}\,\mathrm{m^{-3}}$ (cyan).}
    \label{fig:q95_current}
\end{figure}

\noindent The termination criterion relies on the edge safety factor $q_{95}$ as a proxy for the onset of the MHD instability that deconfines the RE beam. Since the exact $q_{95}$ value at which this instability occurs is uncertain, we examine how sensitive the termination--regeneration cycles are to this threshold. The termination scenario remains almost unaffected with the choice of q95 value as can been seen from Fig. \ref{fig:q95_current}.  Figure~\ref{fig:q95_current} (left) shows the evolution of the RE current for termination thresholds of $q_{95}=1.8$, $2.0$, $2.2$ and $2.6$ at a density of $5\times10^{18}\,\mathrm{m^{-3}}$. Raising the threshold mainly shifts the first termination earlier in time, from $t\approx 87\,\mathrm{ms}$ for $q_{95}=1.8$ to $t\approx 79\,\mathrm{ms}$ for $q_{95}=2.0$ to $t\approx 74\,\mathrm{ms}$ for $q_{95}=2.2$ and $t\approx 64\,\mathrm{ms}$ for $q_{95}=2.6$. After each termination, the $I_{RE}$ is reduced to 1\% of its value at the preceding peak (PTC = 1\%). It then regenerates through avalanche multiplication of the surviving RE population, driven by the induced toroidal electric field. The number of cycles, the peak amplitudes and the time between consecutive terminations are nearly identical for the three thresholds. The choice of $q_{95}$ therefore shifts the termination sequence in time without changing its structure.

Fig. \ref{fig:q95_current}-e  quantifies this result for both Ne densities considered to show that the number of RE beam terminations does not depend on the $q_{95}$ threshold choice. It is four for $5\times10^{18}\,\mathrm{m^{-3}}$ and five for $5\times10^{19}\,\mathrm{m^{-3}}$, so the number of termination--regeneration cycles is set by the density rather than by the termination criterion. The energy channeled into the REs, in contrast, decreases slightly as the threshold increases. It falls from about $60\,\mathrm{MJ}$ to $53\,\mathrm{MJ}$ at $5\times10^{18}\,\mathrm{m^{-3}}$, and from about $82\,\mathrm{MJ}$ to $73\,\mathrm{MJ}$ at $5\times10^{19}\,\mathrm{m^{-3}}$, as $q_{95}$ goes from $1.8$ to $2.6$. In both cases this is a reduction of about 11--12\%. The decrease is consistent with the earlier onset of the first termination at higher thresholds because the beam spends less time at the plateau, so less of the available poloidal magnetic energy is converted into RE kinetic energy before the beam is lost, and therefore there is less scrape-off losses. For all thresholds, the higher density yields about 20--30\, MJ more energy in the REs. Overall, the uncertainty in the $q_{95}$ value at which the beam terminates affects the deposited RE energy by only about 10\%. The predicted number of termination--regeneration cycles is robust to this choice.
\end{multicols}

\begin{multicols}{2}

\subsection{Slow RE beam termination}

In Section~3.3, the RE beam was terminated through a sequence of discrete, fast loss events, each triggered when $q_{95}$ reached 2. This corresponds to a fast termination, in which essentially the whole beam is de-confined on a time scale much shorter than the decay of $I_p$. The actual termination scenario in ITER is uncertain and depends on how slow the vertical motion of the beam triggers MHD activity, the termination may last from a few ms to several tens of ms. We therefore consider here the opposite limiting case of a single, slow termination, in which REs are lost continuously throughout the decay of the beam. Comparing the two limiting cases brackets the possible range of RE losses and allows us to assess how sensitive the energy conversion and the wall energy deposition are to the termination time scale.

As the beam drifts vertically, $q_{95}$ decreases. In the discrete case, a termination was triggered each time $q_{95}$ reached 2. Here, instead, REs are lost continuously at the rate needed to keep $q_{95}$ at 2 so that the net loss of $I_{\mathrm{RE}}$, i.e,\ the losses minus the avalanche regeneration, exactly compensates for the decrease of $q_{95}$ caused by the vertical motion. The beam therefore decays gradually while remaining at the MHD stability limit, $q_{95}\approx2$, without crossing it. This is achieved with a feedback controller on $q_{95}$ that continuously adjusts the perpendicular RE diffusion coefficient $D_{\mathrm{RE}}^{\perp}$, so that the losses increase or decrease as required to hold $q_{95}$ at this value. All other simulation parameters are the same as in Section~3.3.

\begin{figure}[H]
    \centering
    \includegraphics[width=1.0\linewidth]{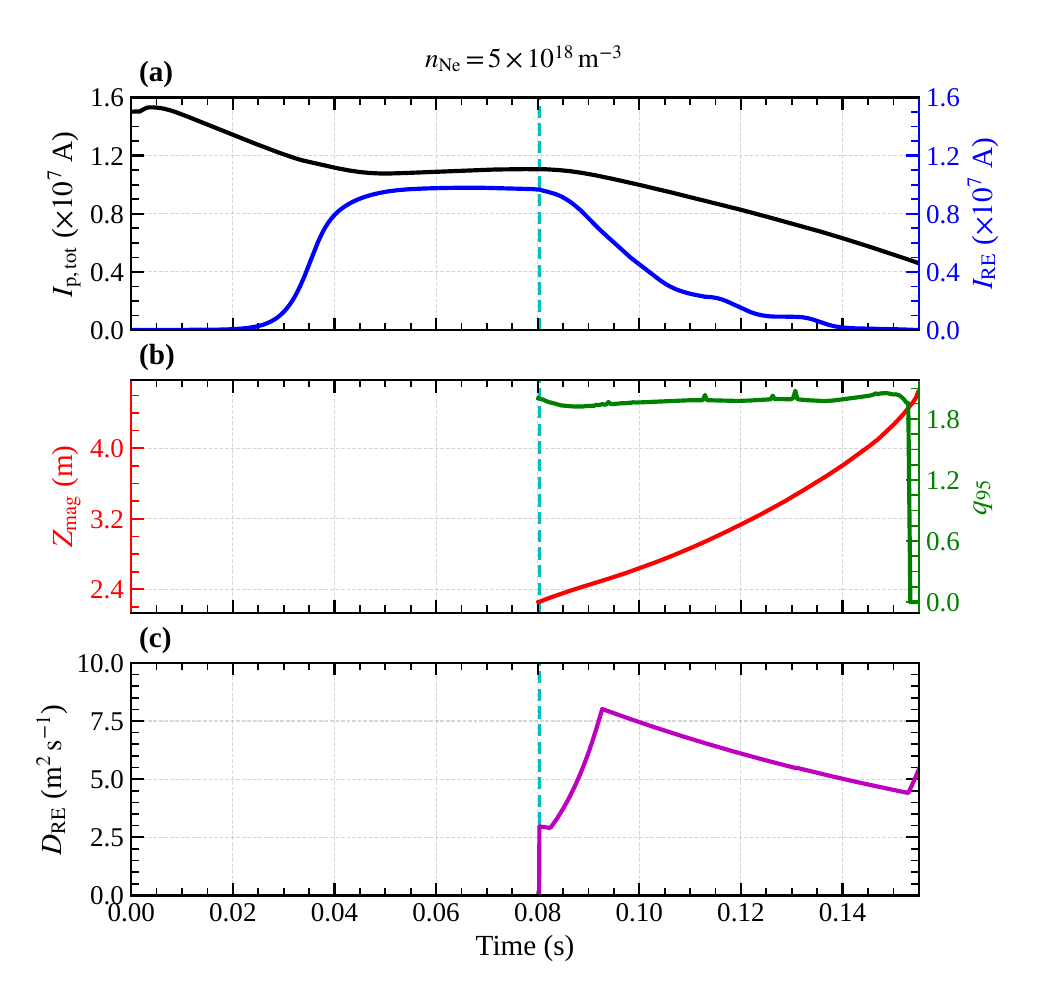}
    \caption{Slow RE beam termination for $n_{\mathrm{Ne}}=5\times10^{18}\,\mathrm{m^{-3}}$. (a) $I_{\mathrm{p}}$ (black) and $I_{\mathrm{RE}}$ (blue). (b) $Z_{\mathrm{mag}}$ (red) and $q_{95}$ (green). (c) $D_{RE}^{\perp}$, set by the feedback controller to keep $q_{95}\approx2$. The cyan dashed line marks the start of the termination.}
    \label{fig:long_e18}
\end{figure}

\begin{figure}[H]
    \centering
    \includegraphics[width=1.0\linewidth]{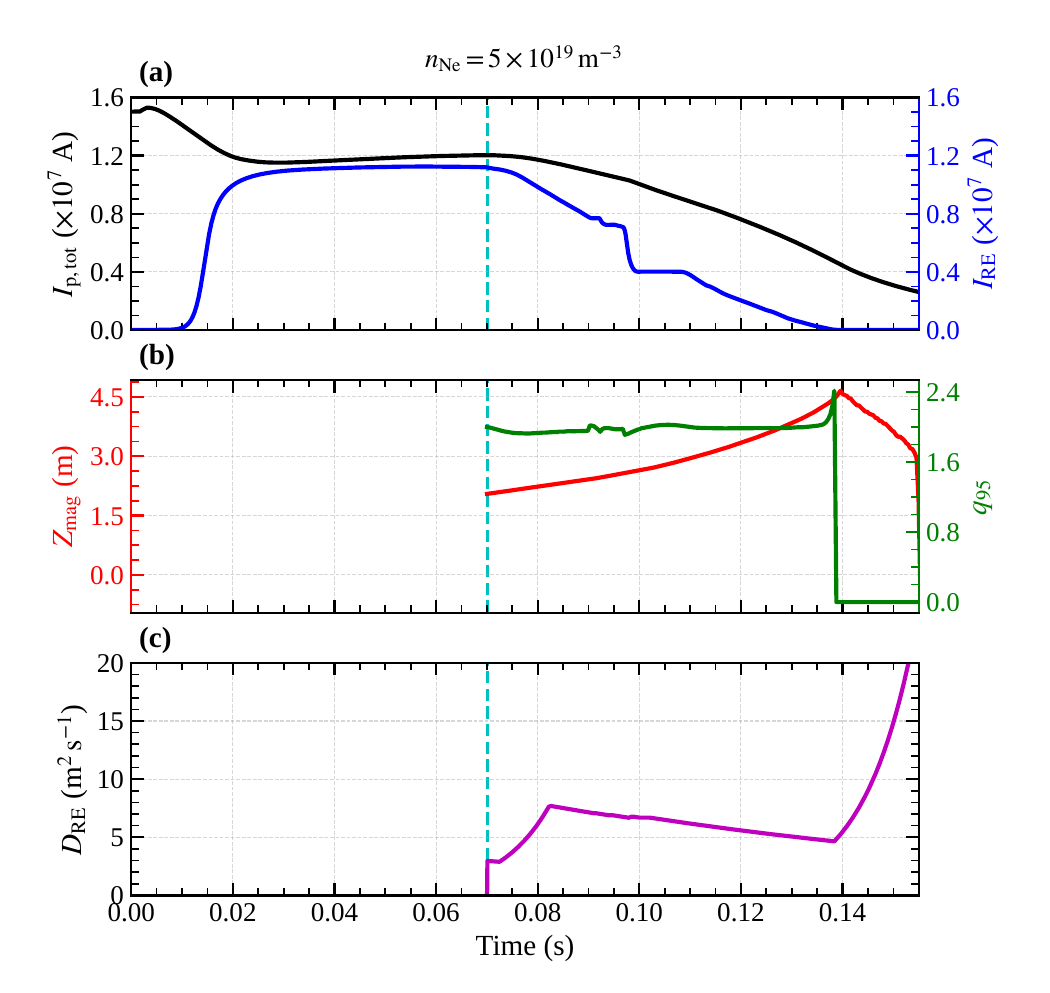}
    \caption{As Fig.~\ref{fig:long_e18}, for $n_{\mathrm{Ne}}=5\times10^{19}\,\mathrm{m^{-3}}$.}
    \label{fig:long_e19}
\end{figure}

Figures~\ref{fig:long_e18} and~\ref{fig:long_e19} show the evolution of the low- and high-Ne cases, respectively. The controller becomes active when $q_{95}$ first reaches 2, at $t\approx0.080$~s for the low-Ne case and $t\approx0.070$~s for the high-Ne case (cyan dashed lines). From then on, $q_{95}$ stays within 1.9--2.1 while $I_{\mathrm{RE}}$ decays and the beam drifts upward. The beam is fully lost when it reaches the upper wall and the closed flux surfaces disappear, at $t\approx0.153$~s and $t\approx0.139$~s, respectively. In both cases, the termination therefore lasts about 70~ms. Throughout most of the termination, $D_{\mathrm{RE}}^{\perp}$ remains small, since only a small additional loss is needed to offset the slow decrease of $q_{95}$, and it increases only towards the end, as the beam approaches the wall.

\subsubsection{Energy deposition on the wall}

\begin{figure}[H]
    \centering
    \includegraphics[width=1.0\linewidth]{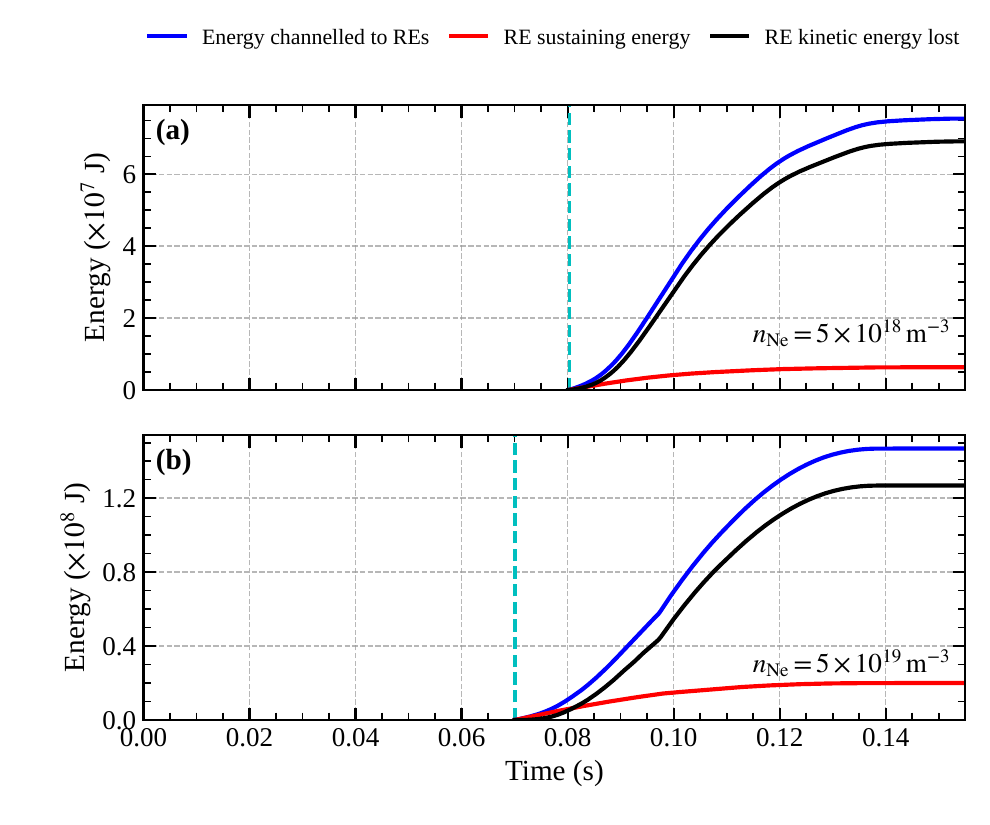}
    \caption{Cumulative energy channelled into the REs (red), energy required to sustain $I_{RE}$ (red) and RE kinetic energy deposited on the wall (black) for (a) $n_{\mathrm{Ne}}=5\times10^{18}\,\mathrm{m^{-3}}$ and (b) $n_{\mathrm{Ne}}=5\times10^{19}\,\mathrm{m^{-3}}$. The cyan dashed lines mark the start of the termination.}
    \label{fig:energy}
\end{figure}

Figure~\ref{fig:energy} shows the cumulative energy channelled into the REs, the energy required to sustain $I_{\mathrm{RE}}$, and their difference, i.e.\ the RE kinetic energy deposited on the wall (Eq.~\eqref{eq:ene_bal}). All three quantities increase throughout the termination and saturate once the beam has fully decayed.

For $n_{\mathrm{Ne}}=5\times10^{18}\,\mathrm{m^{-3}}$, about 76~MJ is channelled into the REs, of which about 69~MJ ($\approx$90\%) is deposited on the wall. For $n_{\mathrm{Ne}}=5\times10^{19}\,\mathrm{m^{-3}}$, these values rise to about 147~MJ and 127~MJ ($\approx$86\%), respectively. In both cases, the energy deposited on the wall exceeds that of the discrete terminations of Section~3.3 (54--56~MJ), and in the high-Ne case it is more than twice as large. This is consistent with previous findings that long terminations increase the conversion of magnetic energy into RE kinetic energy~\cite{alberto2011}. Although the power load on the wall is spread over a longer time, the total energy deposited is substantially larger.

\section{Conclusion and Future work}\label{sec:5}


\noindent 

In this work, we assessed how the quantity of Ne and H assimilated by the ITER DMS affects the metrics that characterise the potential damage caused by REs in a mitigated 15\,MA/5.3\,T ITER major disruptions (MD). To this end, we performed axisymmetric coupled MHD--RE fluid simulations with the reduced MHD model of JOREK, including the free-boundary evolution of the plasma, the surrounding conducting structures and the upward vertical displacement of the plasma column. The TQ was imposed through an enhanced perpendicular heat diffusivity and current flattening through a hyper-resistivity. Ne and H were then injected up to prescribed densities, with the impurity charge states given by coronal equilibrium. During the current quench, the RE fluid evolves self-consistently through avalanche multiplication, which accounts for the bound electrons of partially ionised impurities and the effective critical electric field. REs are lost by scrape-off as the column moves into the wall. The study proceeds in two steps that forms the structure of the paper. First, we determined the maximum avalanche gain without any RE back-reaction, to identify the optimal assimilated quantities, also considering EM and heat load mitigation. Second, we followed realistic multi-MA RE beams through repeated MHD-like terminations and computed the magnetic energy channeled into the REs and deposited onto the plasma-facing components.

In the first part, assimilated H densities of $3\times10^{20}$--$1\times10^{21}\,\mathrm{m^{-3}}$ (13--43\% of an ITER H pellet) and various Ne densities were scanned. An unphysically small seed ($1.5\times10^{-29}$\,MA) was used, so that the $I_{RE}$ never saturates and the maximum avalanche gain $G_{\mathrm{RE,M}}$ is reached. The maximum gain rises steeply with the Ne content, from $\log_{10}G\approx10$ at $10^{18}\,\mathrm{m^{-3}}$ to $\approx20$--$25$ at $10^{20}\,\mathrm{m^{-3}}$, because the bound electrons provide additional targets for knock-on collisions. Additional H dilutes this contribution and lowers the gain, most effectively at high Ne content. Within the scanned range, $n_{\mathrm{Ne}}=5\times10^{18}\,\mathrm{m^{-3}}$ with $n_{\mathrm{H}}=1\times10^{21}\,\mathrm{m^{-3}}$ gives the best compromise. It reduces the maximum avalanche gain by about five to eight orders of magnitude compared with the high-Ne cases, while the CQ time remains just above 150\,ms and the poloidal halo current stays within 1.8--2.2\,MA, i.e.\ within the ITER category I--II electromagnetic load limits and also the radiation fraction is about 90\% for heat load mitigation. A subsequent seed scan for this mixture shows that the tolerable RE current of about 150\,kA corresponds to a primary seed of only $\sim0.15\,\mu$A. With $n_{\mathrm{Ne}}=5\times10^{19}\,\mathrm{m^{-3}}$, MA-level beams form from seeds several orders of magnitude smaller. Unlike previous axisymmetric JOREK studies, which compared only a few injected quantities, this work maps the maximum avalanche gain systematically against the assimilated Ne and H quantities together with the current quench time and halo current, in simulations that include the vertical displacement and scrape-off of the plasma column. This provides a direct link between DMS injection choices and the RE avalanche potential in ITER.

In the second part, a realistic seed produced RE beams of 11.2\,MA and 9.8\,MA for $n_{\mathrm{Ne}}=5\times10^{19}$ and $5\times10^{18}\,\mathrm{m^{-3}}$, respectively. These beams were terminated whenever $q_{95}$ dropped below a prescribed threshold, by raising the $D_{RE}^{\perp}$ to mimic the MHD-induced stochastic de-confinement. Once the losses stop, the residual post-termination current (PTC) re-avalanches into a new beam. Successive termination--reformation cycles therefore occur within a single disruption, with decreasing peak currents, until the plasma current is exhausted. With a fixed PTC of 350\,kA, 8 and 6 terminations occur for the high- and low-Ne cases. The kinetic energy lost to the wall is about 54--56\,MJ in both cases and is deposited in discrete events, mainly on first-wall panels 8 and 9. When the PTC is instead set to a fraction of the preceding peak RE current, the number of terminations and the energy channeled into the REs decrease sharply between 10\% and 1\% and then saturate between 0.1\% and 0.01\%. Note that the PTC level is currently unknown and it will be affected by the degree of field stochastization and limited by the number of trapped REs before the termination. Over this range the number of terminations falls from 9 to 3 for the high-Ne case and from 7 to 2 for the low-Ne case, and the channeled energy drops by roughly a factor of two. Several cycles therefore persist unless each termination removes almost the entire beam. At every PTC, the higher Ne content yields more cycles and more channeled energy, confirming the benefit of low-Ne, high-H mitigation also during the termination phase. In contrast, varying the $q_{95}$ threshold between 1.8 and 2.6 only shifts the termination sequence in time, such that the number of cycles remains unchanged and the $W_{tot}^{RE}$ changes by about 11--12\%. To our knowledge, this is the first JOREK study to follow repeated MHD-like terminations and RE re-avalanches within a single ITER disruption, beyond the first wall contact considered previously. It quantifies how the injected Ne quantity, the efficiency of each termination (PTC) and the termination criterion determine the number of RE impacts and the magnetic-to-kinetic energy deposited on the first wall. Of these, the residual current left after each termination and the Ne content are the dominant factors, whereas the precise $q_{95}$ threshold plays only a secondary role.

Finally, we considered the opposite limiting case to the discrete MHD terminations, a single, slow termination lasting several tens of ms, during which continuous RE losses balance the decrease of $q_{95}$ so that the beam stays at the MHD stability limit $q_{95}\approx2$. In this scenario, a larger fraction of the magnetic energy is converted into RE kinetic energy, and the energy deposited on the wall rises to about 69~MJ and 127~MJ for the low- and high-Ne cases, respectively. This is compared with 54--56~MJ for the discrete terminations. Although the deposition is spread over a longer time, which lowers the peak power load, the total energy reaching the wall is significantly larger, especially at high Ne content. Since the actual termination dynamics in ITER remain uncertain, these two cases bound the expected range of RE energy deposition. Future 3D simulations will be needed to determine which regime is more realistic.

\section{Acknowledgement}
I am extremely thankful to Dr. R Pitts for the fruitful discussion over present work in collaboration. ITER is the Nuclear Facility INB No. 174. This work explores the physics processes during plasma operation of the tokamak when disruptions take place, nevertheless, the nuclear operator is not constrained by the results presented here. The views and opinions expressed herein do not necessarily reflect those of the ITER Organization. The work has been carried out on ITER-cluster as well as on IPR-cluster ANTYA.

\end{multicols}
\end{document}